\documentclass[aps,prl,twocolumn,nofootinbib,superscriptaddress,floatfix]{revtex4-2}

\pdfoutput=1

\usepackage[utf8]{inputenc}
\usepackage{amsmath}
\usepackage{amssymb}
\usepackage{xcolor}
\usepackage{graphicx}
\usepackage{dcolumn}
\usepackage{bm}
\usepackage{microtype}
\usepackage{mathtools}
\usepackage[colorlinks=true,allcolors=blue]{hyperref}
\newsavebox{\panelbox}
\newcommand{\panel}[3][]{%
  \sbox{\panelbox}{\includegraphics[#1]{#3}}%
  \leavevmode
  \rlap{\usebox{\panelbox}}%
  \makebox[\wd\panelbox][l]{%
    \raisebox{\dimexpr\ht\panelbox-\height\relax}{#2}}%
}

\newcommand{\rf}[1]{Eq.~(\ref{#1})}
\newcommand{\rff}[1]{Fig.~\ref{#1}}
\newcommand{\rfc}[1]{Ref.~\cite{#1}}

\definecolor{revisionorange}{RGB}{222,96,0}

\newcommand{\vp}{\vec{p}}
\newcommand{\pz}{p_z}
\newcommand{\pt}{p_\perp}
\newcommand{\vz}{\langle p_z^2\rangle}
\newcommand{\Tiso}{T_{\rm iso}}
\newcommand{\dd}{\mathrm{d}}

\usepackage{tikz}
\usetikzlibrary{arrows.meta,decorations.markings}

\begin{document}
	
\title{Hydrodynamic equivalence of expanding and nonexpanding nonthermal fixed points}

\author{Matisse De Lescluze}
\email{matisse.delescluze@ugent.be}
\affiliation{Department of Physics and Astronomy, Ghent University, 9000 Ghent, Belgium}

\author{David Garc{\'i}a-Fari\~{n}a}
\email{david.garciafarinna@estudiante.uam.es}
\affiliation{Instituto de F\'isica Te\'orica UAM/CSIC, Calle Nicol\'as Cabrera 13-15, 28049 Madrid, Spain}
\affiliation{Departamento de F\'isica Te\'orica, Universidad Aut{\'o}noma de Madrid, Campus de Cantoblanco, 28049 Madrid, Spain}
\affiliation{Department of Physics and Astronomy, Ghent University, 9000 Ghent, Belgium}
	
\author{Michal P. Heller}
\email{michal.p.heller@ugent.be}
\affiliation{Department of Physics and Astronomy, Ghent University, 9000 Ghent, Belgium}

\author{Aleksandr N. Mikheev}
\email{aleksandr.mikheev@uni-konstanz.de}
\affiliation{Department of Physics, University of Konstanz, 78464 Konstanz, Germany}

\begin{abstract}
In ideal hydrodynamics, expanding and nonexpanding fluids share the same local equilibrium description. We establish a far-from-equilibrium analog of this equivalence for the anisotropic nonthermal fixed point governing the early stages of bottom-up thermalization in heavy-ion collisions. Within small-angle kinetic theory for highly occupied gluons, we identify a family of nonexpanding anisotropic attractors. In the strongly anisotropic limit, an exact rescaling of momenta and time maps any nonexpanding 
solution to an expanding one for arbitrary homogeneous longitudinal expansion.
Apart from dilution and redshift, expansion changes only the rate of evolution.
We trace this equivalence to the scaling properties of the collision kernel and propose Rydberg-dressed Bose gases as a tabletop realization.
\end{abstract}

\maketitle
	
\noindent \emph{Introduction.--} Nonthermal fixed points (NTFPs) are dynamical attractors, characterized by self-similar evolution, that can emerge in far-from-equilibrium quantum many-body systems~\cite{Micha:2002ey,Berges:2008wm,PineiroOrioli:2015cpb,Schmied:2018mte,Mikheev:2023juq,Berges:2026ogq}. A system’s dynamics near an NTFP exhibits a dramatic reduction in complexity. For example, the distribution function evolves only through a rescaling of its amplitude and momentum arguments, with the associated exponents and scaling functions defining universality classes. NTFPs have been observed in nonexpanding ultracold atomic gases~\cite{Prufer:2018hto,Erne:2018gmz,Glidden:2020qmu,Martirosyan:2023mml,Gazo:2023exc} and have been suggested to organize the earliest stages of ultrarelativistic heavy-ion collisions~\cite{Baier:2000sb,Berges:2013eia,Berges:2013fga,Kurkela:2015qoa,Schlichting:2019abc}, where matter expands along the beam axis.
	
For overoccupied gluons, one NTFP is known in each setting. Without expansion, energy isotropically cascades to the ultraviolet,
\begin{equation}
    \label{eq:NTFP_iso}
    f(t,p)=A(t)\,f_S\left(B(t)\,p\right),
\end{equation}
with $p\equiv|\vec{p}\,|$, $A\propto t^{\alpha}$, $B\propto t^{\beta}$, where $(\alpha,\beta) = (-\tfrac{4}{7},-\tfrac{1}{7})$~\cite{Kurkela:2012hp,Schlichting:2012es,AbraaoYork:2014hbk}. In a boost-invariant longitudinal expansion, the first stage of the bottom-up scenario of Baier, Mueller, Schiff and Son (BMSS)~\cite{Baier:2000sb} is instead governed by an anisotropic fixed point,
\begin{equation}
	\label{eq:BMSS}
	f(\tau,p_z,p_{\perp})
	=
	A(\tau)\,f_S\left(G(\tau)\,\pz,B(\tau)\,\pt\right),
\end{equation}
with  $A\propto\tau^{\alpha}$, $B\propto\tau^{\beta}$, $G\propto\tau^{\gamma}$, and $(\alpha,\beta,\gamma)=(-\tfrac{2}{3},0,\tfrac{1}{3})$, where 
$\tau$ 
is the proper time and $\pz$ ($\pt$) the longitudinal (transverse) momentum. Classical-statistical simulations in expanding systems confirmed this scaling for gauge fields~\cite{Berges:2013eia,Berges:2013fga} and extended the finding to scalar theories~\cite{Berges:2014bba,Berges:2015ixa}. The expanding and nonexpanding cases host strikingly different fixed points, highlighted by their different symmetries: while the fixed point \eqref{eq:NTFP_iso} is isotropic, the expanding one \eqref{eq:BMSS} is anisotropic. This naturally raises the question: Does such anisotropic scaling require expansion?
	
In this Letter, we show that it does not. Within the kinetic theory of overoccupied gluons in the small-angle elastic scattering approximation~\cite{Blaizot:2013lga,Tanji:2017suk,Blaizot:2019dut}, we identify a transient anisotropic attractor in the absence of expansion, with scaling exponents $(\alpha,\beta,\gamma)=\left(-\tfrac{1}{3},0,-\tfrac{1}{3}\right)$.
For Bjorken flow, a rescaling of longitudinal momentum and time maps this attractor to the BMSS fixed point, including its prescaling regime~\cite{Mazeliauskas:2018yef,DeLescluze:2}.
This correspondence extends beyond the attractors. For strongly anisotropic (longitudinally squeezed) distributions, the rescaling maps every nonexpanding solution to an expanding one for arbitrary homogeneous longitudinal expansion.

This equivalence is hydrodynamic in nature. In ideal hydrodynamics, an expanding fluid is locally in the thermal state of a fluid at rest, and expansion moves it along the family of such states~\cite{Bjorken:1982qr}. An NTFP likewise defines a family of local states, labeled by conserved densities and the time elapsed since a reference point in the self-similar evolution~\cite{Berges:2025ccd}. At the proposed new fixed point, expansion dilutes and redshifts the state and sets the pace of its self-similar evolution without deforming it. For the homogeneous longitudinal flows considered here, this holds even when the expansion rate is not small and constitutes a form of anisotropic hydrodynamics~\cite{Florkowski:2010cf,Martinez:2010sc,Alqahtani:2017mhy} without gradient corrections.
The equivalence rests on the behavior of the collision operator under dilations of the longitudinal momentum, allowing us to identify systems beyond overoccupied gluons that would support anisotropic scaling.
In particular, we argue that Rydberg-dressed Bose gases, whose soft-core interactions suppress large momentum transfers, offer a tabletop route to BMSS-type scaling.
\vspace{6 pt}

\noindent \emph{Setup.--} We consider a spatially homogeneous gluon plasma evolving in the background $\dd s^2=\dd\tau^2-\dd\vec{x}_\perp^{\,2}-L(\tau)^2\dd\zeta^2$, which does not expand for $L=1$ and describes Bjorken flow for $L=\tau/\tau_0$.
If the screening scale is well below typical gluon momenta, elastic gluon scattering is dominated by small momentum transfers, and the kinetic equation takes the Fokker--Planck form at leading logarithmic order~\cite{Mueller:1999pi,Blaizot:2013lga,Tanji:2017suk}. For parity-even distributions in the overoccupied regime, $f\gg1$, it reads
\begin{equation}
	\label{eq:kinetic}
	\partial_\tau f-H\,\pz\,\partial_{\pz}f
	=
    \lambda\,\nabla_{\vp}\cdot
	\big(I_a\nabla_{\vp}f+I_b\,\hat{p}\,f^2\big),
\end{equation}
where $\hat{p}=\vp/|\vp\,|$, $H=\dot{L}/L$ is the longitudinal expansion rate, and $\lambda$ is a dimensionless constant set by the interaction coupling, into which we also absorb the Coulomb logarithm, neglecting its time and angular dependence ~\cite{Boguslavski:2024kbd}.
The diffusion and drift terms	are governed by the moments $I_a=\int_{\vp}f^2$ and $I_b=2\int_{\vp}f/|\vp\,|$, respectively, with $\int_{\vp}\equiv\int\dd^3p/(2\pi)^3$. The Fokker–Planck collision kernel conserves energy, whereas particle number conservation has to be enforced by hand through a boundary condition at $\vec p=0$~\cite{Blaizot:2013lga}. We do not impose it here, since the scaling behavior discussed below is
insensitive to the deep infrared part of the spectrum~\cite{SM}.

\vspace{6 pt}
	
\noindent \emph{Nonexpanding anisotropic NTFP.--}
We first set $L=1$, defining $t=\tau-\tau_0$, and consider distributions squeezed along the longitudinal direction.
To quantify this squeezing, we introduce the moments $M_{n,\ell}\equiv\int_{\vp}|\pz|^n\pt^\ell f$ and define the anisotropy $\xi\equiv \langle\pt^2\rangle/2\vz = M_{0,2}/2M_{2,0}$,
where $\vz=M_{2,0}/M_{0,0}$ and $\langle\pt^2\rangle=M_{0,2}/M_{0,0}$. With this convention, $\xi=1$ at isotropy.

For $\xi\gg1$, longitudinal derivatives dominate the
collision kernel and \rf{eq:kinetic} reduces to
\begin{equation}
    \label{eq:squeezed}
    \partial_t f=\lambda I_a[f]\,\partial_{\pz}^2f,
\end{equation}
up to corrections of relative order $1/\xi$ and away from
the deep infrared region~\cite{SM}. 
Physically, this equation describes longitudinal momentum
diffusion at a rate $\lambda I_a\propto\vz^{-1/2}$,
which decreases as the distribution broadens.

Equation \eqref{eq:squeezed} conserves the transverse distribution $N(\pt)\equiv\int\dd\pz\,f(t,\pz,\pt)/(2\pi)$ and its solutions approach an NTFP of the form (see End Matter)
\begin{equation}
	\label{eq:static}
	f_{\rm FP}(t,\pz,\pt)
	=
	N(\pt)\sqrt{\frac{2\pi}{\vz}}\,\exp\left(-\frac{\pz^2}{2\vz}\right),
\end{equation}
where
\begin{equation}
	\label{eq:clock}
	\vz^{3/2}=\varpi\,T\,,\qquad 
	\varpi\equiv3\sqrt{\pi}\,\lambda\int\!\frac{\dd^2\pt}{(2\pi)^2}\,N(\pt)^2.
\end{equation}
Here, $T=t+t_*$ is the age of the system on the attractor, with an
integration constant $t_*$ set by the initial state~\cite{Berges:2025ccd,Gazo:2023exc,Heller:2023mah}.
Equations~\eqref{eq:static} and \eqref{eq:clock} define a nonexpanding anisotropic NTFP of the form \eqref{eq:BMSS}, with
\begin{equation}
	\label{eq:exponents}
	B=1\,,\qquad A = G = \left(\frac{t+t_*}{t_{\rm ref}}\right)^{-1/3}\,,
\end{equation}
implying the scaling exponents $(\alpha,\beta,\gamma)=(-\tfrac{1}{3},0,-\tfrac{1}{3})$. Here, $t_{\rm ref}$ fixes the normalization of the scaling function. Longitudinal momenta grow as $T^{1/3}$, occupancies drop as $T^{-1/3}$, and the transverse distribution does not evolve. Universality thus resides in the longitudinal profile and the scaling exponents, while the conserved $N(\pt)$ labels a family of attractors.
Perturbations of Eq.~\eqref{eq:static} at fixed transverse density $N$ decay as powers of the age, as do quasinormal modes (QNMs) of NTFPs~\cite{DeLescluze:2025jqx}. Specifically, $\delta f/f\propto A^{\Omega}\propto T^{-\Omega/3}$, with $\Omega=2,3,4,6,\ldots$ (see End Matter for details).

Two effects limit this fixed point. First, the drift term proportional to $I_b$
in \rf{eq:kinetic} builds up an isotropic core at small momenta~\cite{Blaizot:2013lga,Berges:2025ccd,SM}. 
Second, momentum diffusion increases $\vz$ and hence causes the anisotropy to decrease as $\xi=\left(\Tiso/T\right)^{2/3}$ with $\Tiso=(\langle\pt^2\rangle_0/2)^{3/2}/\varpi$.
The squeezed regime thus ends at $T\sim\Tiso$, after which
the system approaches the isotropic cascade, provided it remains overoccupied.
Nevertheless, although transient, the new scaling regime spans a parametrically wide time window $t_*=\xi_0^{-3/2}\Tiso\ll T\ll\Tiso$ at large initial anisotropy $\xi_0$. In the limit $\xi_0\to\infty$, the transient attractor becomes a genuine fixed point.

\begin{figure*}[t]
    \centering
    \panel[width=0.33\linewidth]{(a)}{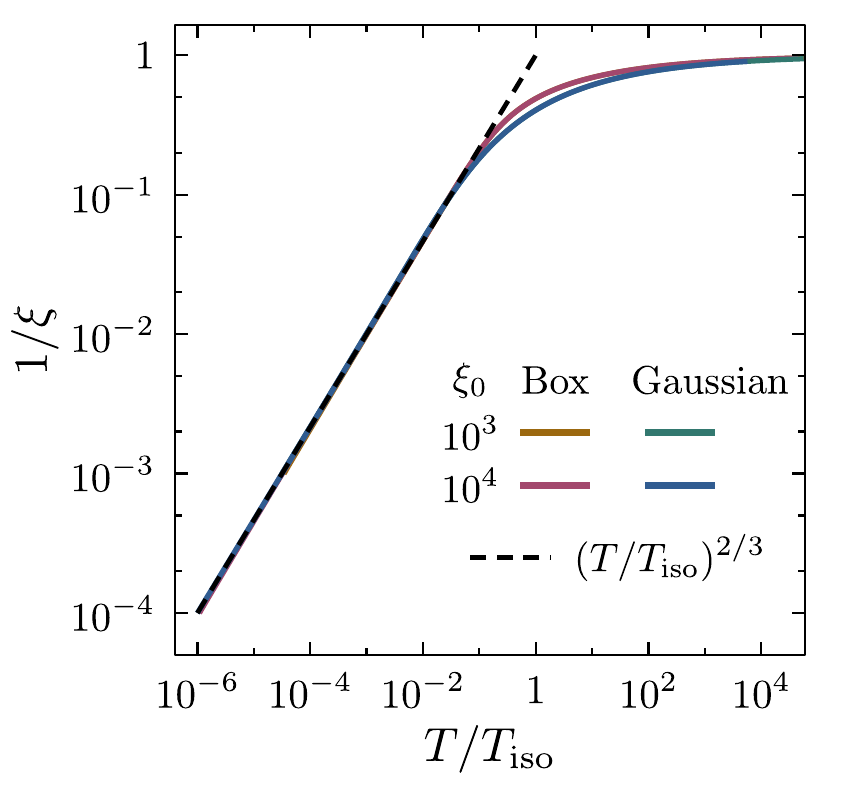}\hfill
    \panel[width=0.33\linewidth]{(b)}{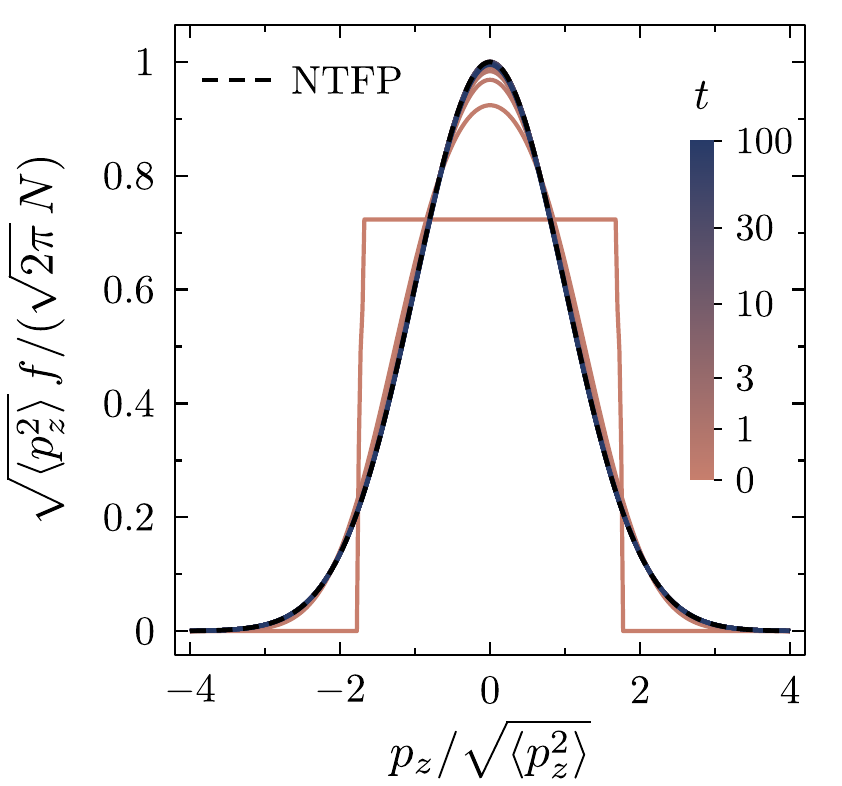}\hfill
    \panel[width=0.33\linewidth]{(c)}{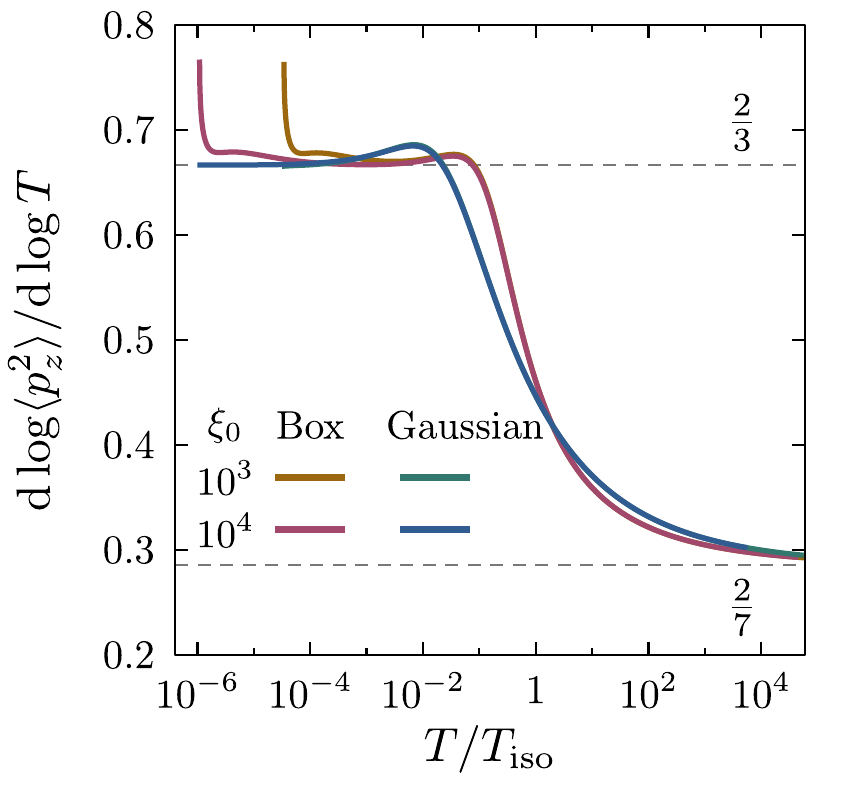}
    \caption{Nonexpanding anisotropic NTFP for the full collision kernel with the initial conditions in Eq.~\eqref{eq:ICsims} with $A_0=1000$, $\sigma=1$ and $\xi_0={10^3,10^4}$.
    (a) For Gaussian and box initial conditions
    the inverse anisotropy follows $\xi^{-1}=(T/\Tiso)^{2/3}$ (dashed)
    until isotropization.
    (b) Rescaled longitudinal profile for the box initial condition with $\xi_0=10^4$ evaluated 
    at $\pt=\sigma$. The distribution function quickly approaches the NTFP solution of Eq.~\eqref{eq:static}.
    (c) Local scaling exponent of $\vz$. It crosses from the anisotropic value $2/3$ to $2/7$
    (dashed lines) as the system becomes isotropic.}
    \label{fig:static}
\end{figure*}
	
\vspace{6 pt}

\noindent 
\emph{Numerical evidence.--}
To test these predictions beyond the squeezed approximation of Eq.~\eqref{eq:squeezed},
we solve the full kinetic equation \eqref{eq:kinetic} for
$L=1$ ($H=0$), starting from Gaussian and box distributions,
\begin{equation}\label{eq:ICsims}
f_{\mathrm{in}}=A_0\begin{cases}
\exp[-(\pt^2+\xi_0\pz^2)/\sigma^2]\vspace{2pt}\\
\Theta\left(\tfrac52\sigma^2-\pt^2-\xi_0\pz^2\right)
\end{cases},
\end{equation}
with initial anisotropy $\xi_0$. We take $A_0=1000$, $\sigma=1$, and $\lambda=2.4\cdot 10^{-7}$ throughout the simulations.

Despite their different initial profiles, both families
approach the parameter-free prediction
$\xi^{-1}=(T/\Tiso)^{2/3}$, with $\Tiso$ fixed by the
initial state [\rff{fig:static}(a)].
This suggests that the proposed NTFP is attractive even for the full collision kernel. This is confirmed in~\rff{fig:static}(b), where we show that the box initial condition quickly approaches the NTFP behavior of Eq.~\eqref{eq:static}.

The duration of this self-similar regime is probed by studying the instantaneous scaling exponent of $\vz$
[\rff{fig:static}(c)]. It develops a plateau at $2/3$
that widens with increasing initial anisotropy, before
drifting towards the value $2/7$ characteristic of the
isotropic cascade.

\vspace{6 pt}
	
\noindent \emph{Expanding case and attractor equivalence.--} We now let $L(\tau)>0$ be arbitrary. In the squeezed regime, \rf{eq:kinetic} becomes $\partial_\tau f-H\pz\partial_{\pz}f=\lambda I_a[f]\partial_{\pz}^2f$, which for Bjorken flow is the model solved in \rfc{DeLescluze:2}. Let $F(t,\pz,\pt)$ be any solution of the nonexpanding problem~\eqref{eq:squeezed}. Then,
\begin{equation}
	\label{eq:map}
	f(\tau,\pz,\pt)=F\big(t(\tau),L(\tau)\pz,\pt\big),\qquad \frac{\dd t}{\dd\tau}=L(\tau),
\end{equation}
solves its expanding counterpart, and every solution of the latter is of this form.
Indeed, free streaming is removed by passing to the comoving momentum $L\pz$, whereupon $I_a[f]=I_a[F]/L$ and $\partial_{\pz}^2=L^2\partial_{L\pz}^2$ leave a single factor of $L$. This factor is absorbed by changing from the proper time $\tau$ of the expanding system to the time $t$ of its nonexpanding counterpart. In general, the map~\eqref{eq:map} holds for any collision kernel that, 
under longitudinal dilations $p_z\to\ell p_z$, acquires a single factor of $\ell$ as in Eq.~\eqref{eq:squeezed}.
Equation~\eqref{eq:map} is our main result. Within the reduced equation~\eqref{eq:squeezed}, expansion rescales longitudinal momenta and changes the rate of aging
but preserves the trajectory in the space of distributions. This holds for arbitrary $L(\tau)$, without assuming proximity to a fixed point or slow expansion.
	
For Bjorken flow 
($L=\tau/\tau_0$) setting $t(\tau_0)=0$ yields
$t=(\tau^2-\tau_0^2)/(2\tau_0)$, so that the expanding dual of the NTFP~\eqref{eq:exponents} is of the form~\eqref{eq:BMSS} with
\begin{equation}
	\label{eq:prescaling}
	A=\left(\frac{\tau^2\pm\tau_*^2}{\tau_{\rm ref}^2}\right)^{-1/3},\qquad G=L\, A,\qquad B=1,
\end{equation}
where $\tau_{\rm ref}^2\equiv2\tau_0t_{\rm ref}$ and $\pm\tau_*^2\equiv2\tau_0t_*-\tau_0^2$. This is the prescaling attractor of \rfc{DeLescluze:2}, which attains the form~\eqref{eq:BMSS} before the scaling exponents settle to their fixed-point values~\cite{Mazeliauskas:2018yef}. For power-law expansion, $L\propto\tau^{r}$ with $r>-1$, the exponents are $(\alpha,\beta,\gamma)=\left(-\tfrac{1+r}{3},0,\tfrac{2r-1}{3}\right)$. At $r=1/2$, expansion and collisions balance, maintaining a constant anisotropy.

\begin{figure*}[t]
    \centering
    \panel[width=0.49\linewidth]{(a)}{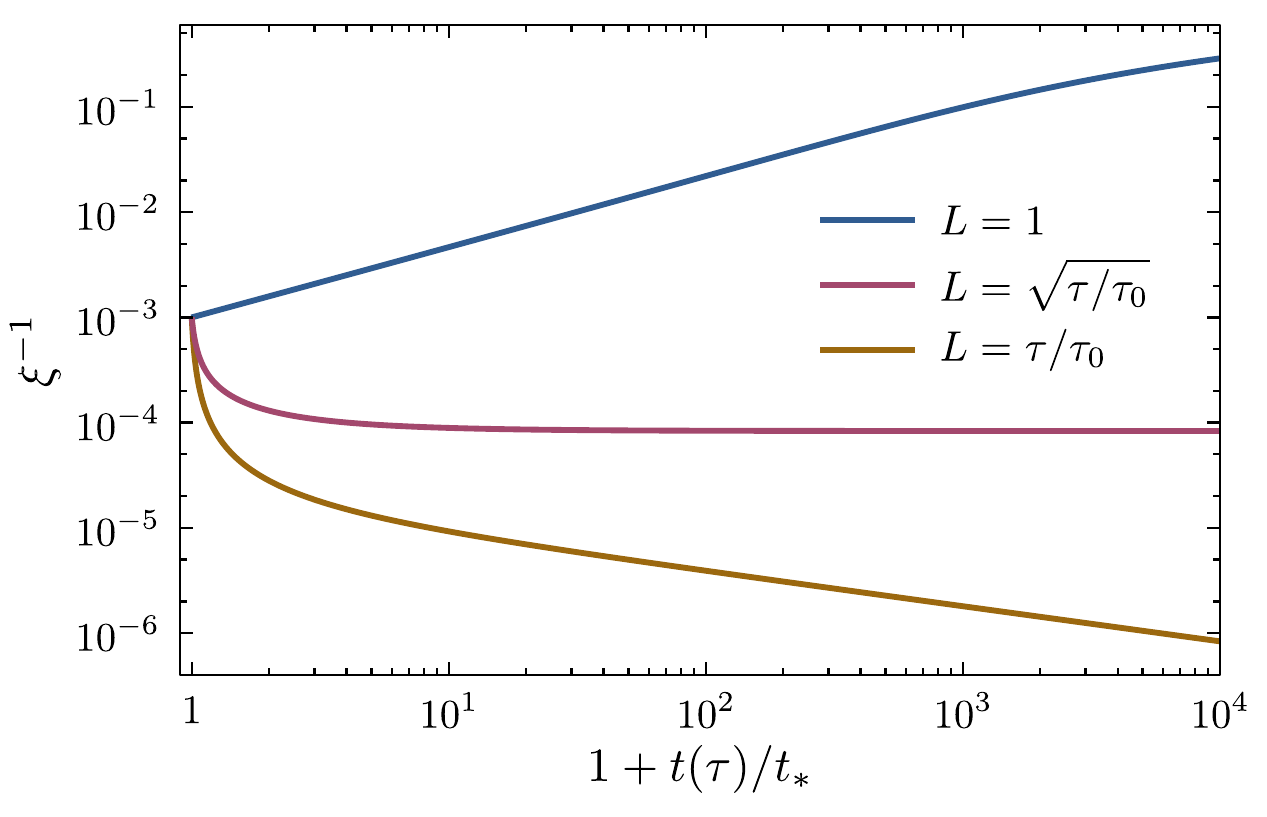}\hfill
    \panel[width=0.49\linewidth]{(b)}{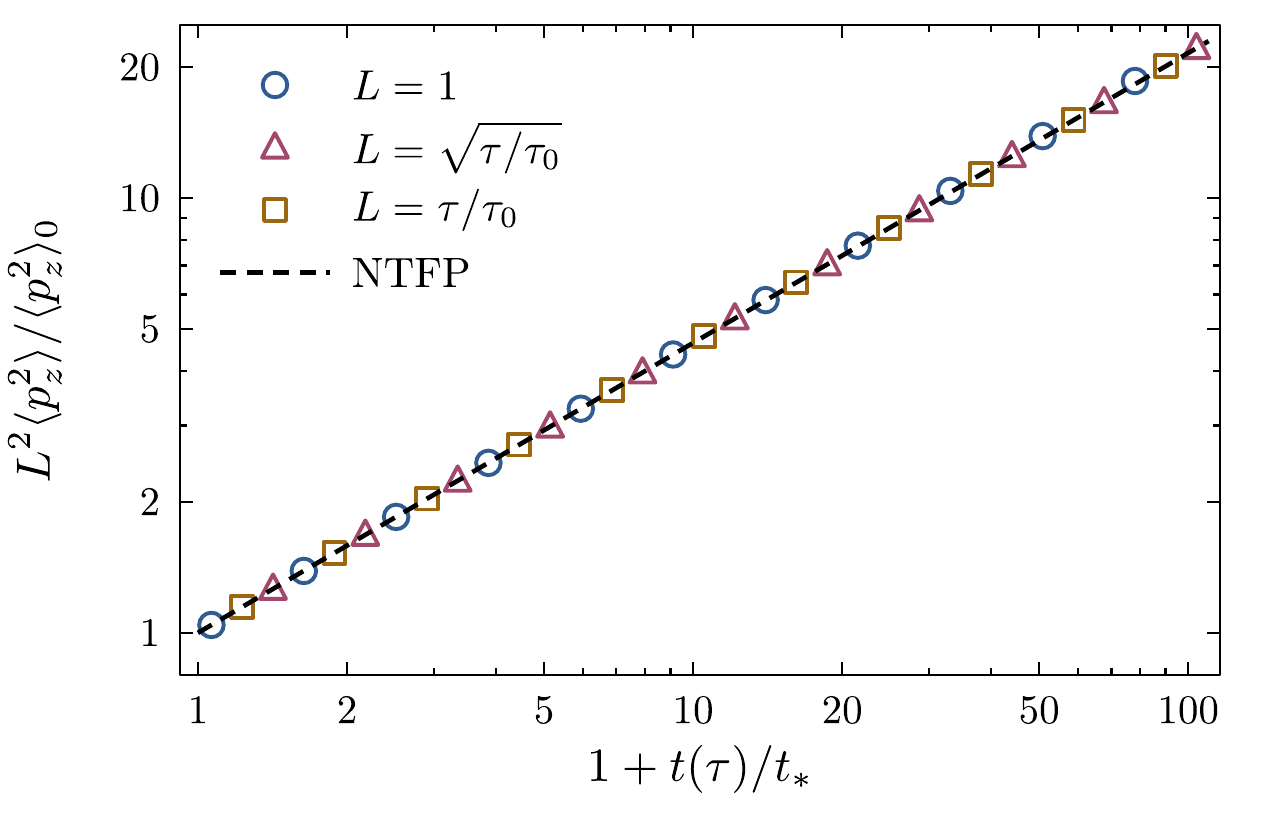}
    \caption{Full kinetic evolution from a common Gaussian initial state ($\xi_0=10^3$). (a) Without expansion ($L=1$), longitudinal diffusion drives the system toward isotropy. In Bjorken flow ($L=\tau/\tau_0$), expansion dominates over diffusion, driving the system deeper into the anisotropic regime underlying the NTFP. For $L=\sqrt{\tau/\tau_0}$, the two effects balance and $\xi^{-1}$ approaches a plateau. (b) Despite these qualitatively different evolutions, the three curves collapse in the variables of \rf{eq:map} onto the universal NTFP prediction $L^2\vz/\vz_0=[1+t(\tau)/t_*]^{2/3}$ (dashed).}
    \label{fig:equivalence}
\end{figure*}

Equation~\eqref{eq:map} is exact for the reduced kinetic theory~\eqref{eq:squeezed}. For the full Fokker--Planck kernel~\eqref{eq:kinetic}, the rescaling leaves a factor $L^{-2}$ in front of transverse diffusion, while the drift term retains an explicit dependence on $L$ through $|\vp|=\sqrt{\pt^2+q_z^2/L^2}$, where $q_z=L\pz$. 
Both contributions are, however, suppressed by $1/\xi$, so that the map remains accurate as long as both systems are strongly anisotropic. 

The accuracy of the map is demonstrated in Fig.~\ref{fig:equivalence}. While
the interplay of redshift and collisional broadening leads to markedly different anisotropy evolutions for different $L(\tau)$ [Fig.~\ref{fig:equivalence}(a)], the underlying universality is revealed in the transformed momentum and time variables: the comoving moment $L^2\vz/\vz_0$, plotted against $t(\tau)$, collapses onto the NTFP prediction [Fig.~\ref{fig:equivalence}(b)].

Since corrections to the squeezed approximation scale as $1/\xi$, sufficiently strong expansion can sustain the very scaling regime that collisions eventually spoil in the nonexpanding system. In Bjorken flow, for instance, $\xi\propto\tau^{2/3}$, and the system evolves deeper into the scaling regime even as its nonexpanding counterpart approaches isotropy.

\vspace{6 pt}

\noindent \emph{Anisotropic hydrodynamics.--}
In the absence of expansion, the reduced kinetic equation~\eqref{eq:squeezed} admits an infinite set of conservation laws. Since collisions exchange only longitudinal momentum, the number of particles in each interval of transverse momentum is separately conserved. The corresponding charge densities satisfy
\begin{equation}
    \label{eq:shell}
    Q(\pt')\equiv\int_{\vp}\frac{2\pi}{\pt}\,\delta(\pt'-\pt)\,f,
    \qquad \partial_t Q(\pt')=0.
\end{equation}
For the NTFP, $Q(\pt)= N(\pt)$, cf. the discussion above Eq.~\eqref{eq:static}. Remarkably, these densities, together with the age $T$, fully determine the dynamics on the attractor.

This observation suggests that the NTFP can be viewed as an anisotropic far-from-equilibrium fluid, in the spirit of \rfc{Berges:2025ccd}. In this picture, \rf{eq:map} is a hydrodynamic map that locally identifies the expanding NTFP with its nonexpanding counterpart~\eqref{eq:static}, with the charge densities now evolving in time.

To see this explicitly, we apply the map to \rf{eq:static} and write the resulting distribution as
\begin{equation}
    \label{eq:localNTFP}
    f_{\rm FP}(\tau,\pz,\pt)
    =\mathcal N(\tau,\pt)\sqrt{\frac{2\pi}{\vz}}\,
    \exp\left(-\frac{\pz^2}{2\vz}\right),
\end{equation}
where $N(\tau,\pt)=N(\pt)/L(\tau)$. 
Since longitudinal expansion preserves $\pt$, the local charge densities $N(\tau,\pt)$ evolve solely through dilution. We further define the local age $\mathcal T$ through \rf{eq:clock}, with $N$ replaced by the local charge densities $\mathcal N$,
\begin{equation}
    \vz^{3/2}=\varpi_{\rm loc}\mathcal T,\qquad
    \varpi_{\rm loc}\equiv3\sqrt{\pi}\,\lambda
    \int_\perp\mathcal N^2=\frac{\varpi}{L^2},
\end{equation}
where $\int_\perp\equiv\int\dd^2\pt/(2\pi)^2$. 

The map \eqref{eq:map} relates the age $T=t+t_*$ of the nonexpanding counterpart to the local age through $\mathcal T(\tau)=(t(\tau)+t_*)/L(\tau)$. Using the time map $\dd t/\dd\tau=L$ and accounting for the dilution of the charge densities, the hydrodynamic equations governing the expanding NTFP therefore read
\begin{equation}
    \label{eq:hydro}
    \partial_\tau(L\mathcal N)=0,\qquad
    \partial_\tau\mathcal T+H\mathcal T=1.
\end{equation}

\noindent The physical content of these equations becomes transparent at the level of the stress tensor. In the squeezed limit, the transverse and longitudinal pressures are given by $P_T=\varepsilon/2$ and $P_L=\vz J$, respectively, where $\varepsilon\equiv\int_{\vp}|\vp|f \simeq\int_\perp\pt\,\mathcal N$ is the energy density
and $J\equiv\int_\perp\mathcal N/\pt$. The hydrodynamic equations \eqref{eq:hydro} then imply
\begin{equation}
    \label{eq:stress}
    \partial_\tau P_T=-H P_T,\qquad
    \partial_\tau P_L=-3H P_L+\frac{2P_L}{3\mathcal{T}}.
\end{equation}
Expansion thus reduces the pressures through dilution and longitudinal redshift, whereas collisions build up longitudinal pressure at a rate set by the age $\mathcal{T}$.

Unlike for the isotropic cascade, whose pressure is fixed by the energy density alone~\cite{Berges:2025ccd}, the longitudinal pressure here also depends on the age.
Since $\mathcal{T}^{-1}=\varpi_{\rm loc}(J/P_L)^{3/2}$, we can equivalently formulate the hydrodynamic equations in terms of the charge densities and $P_L$. This choice of variables parallels anisotropic matching~\cite{Tinti:2015xwa} and the evolution of $P_L$ in \rfc{Molnar:2016gwq}.

Remarkably, this hydrodynamic description does not require expansion to be slow compared with collisional broadening. In Bjorken flow, for instance, expansion and collisional broadening contribute at the same parametric order to the evolution of $P_L$, since $\mathcal{T}\to\tau/2$ at late times. Nevertheless, in the squeezed limit, the effect of longitudinal expansion is fully captured by the evolution of the charge densities and age, irrespective of the expansion rate. Consequently, unlike for the isotropic cascade~\cite{Berges:2025ccd}, there are no viscous corrections~\cite{Bazow:2013ifa} to Eqs.~\eqref{eq:hydro} and \eqref{eq:stress} at any order in gradients. We stress that the absence of viscous corrections holds for the homogeneous longitudinal flows considered here and need not extend to systems with transverse gradients.

Despite the absence of viscous corrections, the considered hydrodynamics is not ideal, as entropy production through collisional broadening is intrinsic to the scaling dynamics near NTFPs. Under \rf{eq:map}, however, the comoving entropy density $Ls(\tau)$ equals the entropy density of the nonexpanding solution at $t(\tau)$, so that expansion introduces no additional source of entropy~\cite{SM}. Just as ideal Bjorken flow describes the expansion of matter in local thermal equilibrium, the BMSS fixed point describes the expansion of matter locally following the nonthermal scaling dynamics of \rf{eq:static}. The crucial difference is that the latter is intrinsically entropy-producing.

\vspace{6 pt}
\noindent \emph{Prospects for tabletop realizations of anisotropic attractors.--} 
The hydrodynamic equivalence established here allows one to access the dynamics underlying the BMSS fixed point without expansion: its scaling exponents, prescaling, and QNMs all follow from the nonexpanding attractor~\eqref{eq:static}--\eqref{eq:exponents} via \rf{eq:map}. While overoccupied gluons cannot be directly probed in experiments, scaling near NTFPs has been observed in ultracold Bose gases~\cite{Prufer:2018hto,Erne:2018gmz,Glidden:2020qmu,Martirosyan:2023mml,Gazo:2023exc}, albeit for different fixed points. This motivates the search for a tabletop realization of analogous anisotropic dynamics.
	
A natural candidate is suggested by longitudinally expanding scalar fields with quartic interactions, which exhibit the scaling exponents and even the scaling function found in gauge theories~\cite{Berges:2014bba,Berges:2015ixa}. This correspondence, however, does not extend to nonexpanding systems. In our classical-statistical simulations of nonexpanding $\lambda\phi^4$ theory for strongly squeezed initial distributions, longitudinal momenta instead broaden nearly exponentially rather than algebraically, leading to a rapid loss of anisotropy without an intermediate scaling regime (see End Matter). The physical reason is that contact interactions do not favor small momentum transfers: a single collision can change $p_z$ by an amount comparable to the longitudinal width itself. Longitudinal momentum broadening is then not diffusive and, unlike in Eq.~\eqref{eq:clock}, does not slow down as the distribution widens. We therefore do not expect the attractor~\eqref{eq:static} in nonexpanding systems dominated by contact interactions, including conventional ultracold Bose gases.

At the same time, the kinetic mechanism established in this work can serve as a guide for identifying other systems that support anisotropic scaling without expansion. The mechanism relies on longitudinal momentum diffusion with a coefficient quadratic in $f$ and independent of $p_z$. Such a diffusion description emerges when the characteristic momentum transfers are small compared with the longitudinal momentum width, as is the case for screened small-angle scattering in gauge theories. 
	
In the context of ultracold atomic gases, one possibility to engineer this hierarchy is to use Rydberg-dressed atoms~\cite{Henkel:2010,Johnson:2010utd,Zeiher:2016ynn,Weckesser:2024bpd}. Rydberg dressing generates a soft-core potential $U(r)=U_0/[1+(r/R_c)^6]$, whose Fourier transform suppresses momentum transfers beyond $R_c^{-1}$. For $R_c^{-1}\ll\vz^{1/2}$, the bosonic Boltzmann equation reduces, in the highly occupied and strongly anisotropic regime, to a longitudinal diffusion equation~\cite{SM}
\begin{equation}
	\partial_t f=D[f](\pt)\,\partial_{\pz}^2f\,,\quad D[f](\pt)=\int_{\mathbf{k}}\frac{\kappa f^2(\mathbf{k})}{|\vec{p}_\perp-\vec{k}_\perp|}\,.
	\label{eq:rydbergFP}
\end{equation}
Here, $\kappa$ is determined by the interaction potential and the atomic mass $M$. Equation~\eqref{eq:rydbergFP} differs from \rf{eq:squeezed} only through the transverse momentum dependence of the diffusion coefficient. Crucially, it conserves $N(\pt)$ and acquires the same single factor
of $\ell$ under longitudinal dilations, so that the map~\eqref{eq:map}
applies unchanged.

The resulting anisotropic attractor exhibits the same scaling exponents as its gluonic counterpart, $(\alpha,\beta,\gamma)=(-1/3,0,-1/3)$, but with a $\pt$-dependent Gaussian longitudinal width~\cite{SM}. Its expanding image under \rf{eq:map} exhibits BMSS-type scaling, albeit with a different scaling function. Moreover, despite this difference, the hydrodynamical description of Eq.~\eqref{eq:hydro} remains unchanged.

Accessing this regime requires the hierarchy $R_c^{-1}\ll\vz^{1/2}\ll\langle\pt^2\rangle^{1/2}$ at high occupancies and weak coupling, imposing demanding experimental constraints~\cite{SM}. Independently of these constraints, classical-statistical simulations of the nonlocal Gross--Pitaevskii equation~\cite{Henkel:2010} can directly test the predicted $t^{1/3}$ growth of the longitudinal momentum width. Rydberg-dressed Bose gases may thus provide experimental access to the physics underlying BMSS scaling without having to reproduce the expansion itself.

\vspace{6 pt}
\noindent \emph{Summary and outlook.--} Anisotropic scaling, traditionally associated with longitudinal expansion in gauge theories, can emerge even in its absence. Within small-angle kinetic theory, we have identified a family of anisotropic intermediate attractors whose range of validity grows with the initial anisotropy. The expanding attractor of \rfc{DeLescluze:2}, governing first-stage BMSS scaling, emerges as the hydrodynamic image of this nonexpanding NTFP. More generally, the hydrodynamic equivalence predicts the dynamics for arbitrary homogeneous longitudinal expansion from a single nonexpanding solution, accounting for scaling exponents, prescaling, QNMs, and entropy production. Which dynamics can be related in this way is determined by how the collision operator transforms under longitudinal momentum dilations.
	
For gauge theories, an immediate question is whether this picture survives beyond elastic kinetic theory, particularly in the presence of 
anisotropic screening \cite{Mrowczynski:2000ed,Romatschke:2003ms},
plasma instabilities~\cite{Mrowczynski:1993qm,Arnold:2003rq,Bodeker:2005nv,Kurkela:2011ti,Kurkela:2011ub} and inelastic processes~\cite{Baier:2000sb,Arnold:2002zm}. Classical-statistical simulations of nonexpanding gauge fields with strongly anisotropic initial distributions could distinguish the scaling laws \eqref{eq:exponents} from their instability-driven alternatives without the complications of expansion. Our hydrodynamic equivalence also provides a starting point for formulating adiabatic hydrodynamization~\cite{Brewer:2019oha,Brewer:2022vkq,Rajagopal:2024lou,Rajagopal:2025nca} and attractodynamics~\cite{DuPlessis:2026} in nonexpanding systems.
	
Beyond gauge theories, our analysis identifies Rydberg-dressed Bose gases as a promising route to tabletop realizations of analogous anisotropic scaling. Even for contact interactions, collective many-body effects in the highly occupied infrared regime generate a momentum-dependent effective scattering vertex~\cite{PineiroOrioli:2015cpb,Chantesana:2018qsb}, potentially altering the conclusions of perturbative kinetic theory. Whether such dynamics can support anisotropic scaling remains an open question for classical-field simulations and experiments. More generally, our results suggest that scaling phenomena characteristic of rapidly expanding matter in heavy-ion collisions at ultrahigh energies may be experimentally accessible at low energies without reproducing the expansion itself.
	
\vspace{6 pt}
\noindent \emph{Acknowledgements.--} MPH would like to thank Guy Moore for pointing out the relevance of anisotropic screening. This project has received funding from the European Research Council (ERC) under the European Union’s Horizon 2020 research and innovation programme (grant number: 101089093 / project acronym: High-TheQ). Views and opinions expressed are however those of the authors only and do not necessarily reflect those of the European Union or the European Research Council. Neither the European Union nor the granting authority can be held responsible for them. The work of ANM is supported by the Deutsche Forschungsgemeinschaft (DFG) via project numbers 425217212 (SFB1432) and 521530974 (FOR5688).
The work of DGF is supported by FPI grant PRE2022-101810 and through the grants CEX2025-001574-S and PID2024-156043NB-I00, funded by MCIN/AEI/10.13039/501100011033, and ERDF, EU. The work of MD was made possible through the support of the Enrico Fermi Fellowships led by the Center for Spacetime and
the Quantum, and supported by Grant ID \#63132 from the John Templeton Foundation. The opinions expressed in this
publication are those of the author(s) and do not necessarily reflect the views of the John Templeton Foundation or
those of the Center for Spacetime and the Quantum.
	
\vspace{6 pt}
\noindent \emph{Data availability.--} The numerical codes and the data that support the findings of this Letter are available from the authors upon reasonable request.
	
\bibliographystyle{bibstyl}
\bibliography{arxiv_references}

@article{Berges:2026ogq,
    author = "Berges, J.",
    title = "{Nonthermal fixed points: Universal dynamics far from equilibrium}",
    eprint = "2611.37148",
    archivePrefix = "arXiv",
    primaryClass = "hep-ph",
    month = "11",
    year = "2026"
}

@article{Schmied:2018mte,
    author = "Schmied, Christian-Marcel and Mikheev, Aleksandr N. and Gasenzer, Thomas",
    title = "{Non-thermal fixed points: Universal dynamics far from equilibrium}",
    eprint = "1810.08143",
    archivePrefix = "arXiv",
    primaryClass = "cond-mat.quant-gas",
    doi = "10.1142/S0217751X19410069",
    journal = "Int. J. Mod. Phys. A",
    volume = "34",
    number = "29",
    pages = "1941006",
    year = "2019"
}

@article{Mrowczynski:2000ed,
    author = "Mrowczynski, Stanislaw and Thoma, Markus H.",
    title = "{Hard loop approach to anisotropic systems}",
    eprint = "hep-ph/0001164",
    archivePrefix = "arXiv",
    doi = "10.1103/PhysRevD.62.036011",
    journal = "Phys. Rev. D",
    volume = "62",
    pages = "036011",
    year = "2000"
}

@article{Molnar:2016gwq,
    author = "Moln{\'a}r, Etele and Niemi, Harri and Rischke, Dirk H.",
    title = "{Closing the equations of motion of anisotropic fluid dynamics by a judicious choice of a moment of the Boltzmann equation}",
    eprint = "1606.09019",
    archivePrefix = "arXiv",
    primaryClass = "nucl-th",
    doi = "10.1103/PhysRevD.94.125003",
    journal = "Phys. Rev. D",
    volume = "94",
    number = "12",
    pages = "125003",
    year = "2016"
}

@article{Tinti:2015xwa,
    author = "Tinti, Leonardo",
    title = "{Anisotropic matching principle for the hydrodynamic expansion}",
    eprint = "1506.07164",
    archivePrefix = "arXiv",
    primaryClass = "hep-ph",
    doi = "10.1103/PhysRevC.94.044902",
    journal = "Phys. Rev. C",
    volume = "94",
    number = "4",
    pages = "044902",
    year = "2016"
}

@article{Heller:2023mah,
    author = "Heller, Michal P. and Mazeliauskas, Aleksas and Preis, Thimo",
    title = "{Prescaling Relaxation to Nonthermal Attractors}",
    eprint = "2307.07545",
    archivePrefix = "arXiv",
    primaryClass = "hep-th",
    doi = "10.1103/PhysRevLett.132.071602",
    journal = "Phys. Rev. Lett.",
    volume = "132",
    number = "7",
    pages = "071602",
    year = "2024"
}

@article{Brewer:2019oha,
    author = "Brewer, Jasmine and Yan, Li and Yin, Yi",
    title = "{Adiabatic hydrodynamization in rapidly-expanding quark{\textendash}gluon plasma}",
    eprint = "1910.00021",
    archivePrefix = "arXiv",
    primaryClass = "nucl-th",
    reportNumber = "MIT-CTP/5141",
    doi = "10.1016/j.physletb.2021.136189",
    journal = "Phys. Lett. B",
    volume = "816",
    pages = "136189",
    year = "2021"
}

@article{Brewer:2022vkq,
    author = "Brewer, Jasmine and Scheihing-Hitschfeld, Bruno and Yin, Yi",
    title = "{Scaling and adiabaticity in a rapidly expanding gluon plasma}",
    eprint = "2203.02427",
    archivePrefix = "arXiv",
    primaryClass = "hep-ph",
    reportNumber = "CERN-TH-2022-026, MIT-CTP/5411",
    doi = "10.1007/JHEP05(2022)145",
    journal = "JHEP",
    volume = "05",
    pages = "145",
    year = "2022"
}

@article{Berges:2013fga,
    author = "Berges, Juergen and Boguslavski, Kirill and Schlichting, Soeren and Venugopalan, Raju",
    title = "{Universal attractor in a highly occupied non-Abelian plasma}",
    eprint = "1311.3005",
    archivePrefix = "arXiv",
    primaryClass = "hep-ph",
    doi = "10.1103/PhysRevD.89.114007",
    journal = "Phys. Rev. D",
    volume = "89",
    number = "11",
    pages = "114007",
    year = "2014"
}

@article{Rajagopal:2024lou,
    author = "Rajagopal, Krishna and Scheihing-Hitschfeld, Bruno and Steinhorst, Rachel",
    title = "{Adiabatic Hydrodynamization and the emergence of attractors: a unified description of hydrodynamization in kinetic theory}",
    eprint = "2405.17545",
    archivePrefix = "arXiv",
    primaryClass = "hep-ph",
    reportNumber = "MIT-CTP/5724",
    doi = "10.1007/JHEP04(2025)028",
    journal = "JHEP",
    volume = "04",
    pages = "028",
    year = "2025"
}

@article{Rajagopal:2025nca,
    author = "Rajagopal, Krishna and Scheihing-Hitschfeld, Bruno and Steinhorst, Rachel",
    title = "{Attractors Without Scaling: Adiabatic Hydrodynamization With and Without Inelastic Scattering}",
    eprint = "2507.21232",
    archivePrefix = "arXiv",
    primaryClass = "hep-ph",
    reportNumber = "MIT-CTP/5898",
    journal = "JHEP",
    volume = "03",
    pages = "003",
    year = "2026"
}

@article{Mazeliauskas:2018yef,
    author = {Mazeliauskas, Aleksas and Berges, J{\"u}rgen},
    title = "{Prescaling and far-from-equilibrium hydrodynamics in the quark-gluon plasma}",
    eprint = "1810.10554",
    archivePrefix = "arXiv",
    primaryClass = "hep-ph",
    doi = "10.1103/PhysRevLett.122.122301",
    journal = "Phys. Rev. Lett.",
    volume = "122",
    number = "12",
    pages = "122301",
    year = "2019"
}

@article{Berges:2008wm,
    author = "Berges, Juergen and Rothkopf, Alexander. and Schmidt, Jonas",
    title = "{Non-thermal fixed points: Effective weak-coupling for strongly correlated systems far from equilibrium}",
    eprint = "0803.0131",
    archivePrefix = "arXiv",
    primaryClass = "hep-ph",
    reportNumber = "TKYNT-08-02, DESY-08-020",
    doi = "10.1103/PhysRevLett.101.041603",
    journal = "Phys. Rev. Lett.",
    volume = "101",
    pages = "041603",
    year = "2008"
}

@article{Mikheev:2023juq,
    author = "Mikheev, Aleksandr N. and Siovitz, Ido and Gasenzer, Thomas",
    title = "{Universal dynamics and non-thermal fixed points in quantum fluids far from equilibrium}",
    eprint = "2304.12464",
    archivePrefix = "arXiv",
    primaryClass = "cond-mat.quant-gas",
    doi = "10.1140/epjs/s11734-023-00974-7",
    journal = "Eur. Phys. J. ST",
    volume = "232",
    number = "20-22",
    pages = "3393--3415",
    year = "2023"
}

@article{Berges:2014bba,
    author = "Berges, J. and Boguslavski, K. and Schlichting, S. and Venugopalan, R.",
    title = "{Universality far from equilibrium: From superfluid Bose gases to heavy-ion collisions}",
    eprint = "1408.1670",
    archivePrefix = "arXiv",
    primaryClass = "hep-ph",
    doi = "10.1103/PhysRevLett.114.061601",
    journal = "Phys. Rev. Lett.",
    volume = "114",
    number = "6",
    pages = "061601",
    year = "2015"
}

@article{Schlichting:2019abc,
    author = "Schlichting, Soeren and Teaney, Derek",
    title = "{The First fm/c of Heavy-Ion Collisions}",
    eprint = "1908.02113",
    archivePrefix = "arXiv",
    primaryClass = "nucl-th",
    doi = "10.1146/annurev-nucl-101918-023825",
    journal = "Ann. Rev. Nucl. Part. Sci.",
    volume = "69",
    pages = "447--476",
    year = "2019"
}

@article{Tanji:2017suk,
    author = "Tanji, Naoto and Venugopalan, Raju",
    title = "{Effective kinetic description of the expanding overoccupied Glasma}",
    eprint = "1703.01372",
    archivePrefix = "arXiv",
    primaryClass = "hep-ph",
    doi = "10.1103/PhysRevD.95.094009",
    journal = "Phys. Rev. D",
    volume = "95",
    number = "9",
    pages = "094009",
    year = "2017"
}

@article{Glidden:2020qmu,
    author = "Glidden, Jake A. P. and Eigen, Christoph and Dogra, Lena H. and Hilker, Timon A. and Smith, Robert P. and Hadzibabic, Zoran",
    title = "{Bidirectional dynamic scaling in an isolated Bose gas far from equilibrium}",
    eprint = "2006.01118",
    archivePrefix = "arXiv",
    primaryClass = "cond-mat.quant-gas",
    doi = "10.1038/s41567-020-01114-x",
    journal = "Nature Phys.",
    volume = "17",
    number = "4",
    pages = "457--461",
    year = "2021"
}

@article{Prufer:2018hto,
    author = {Pr{\"u}fer, Maximilian and Kunkel, Philipp and Strobel, Helmut and Lannig, Stefan and Linnemann, Daniel and Schmied, Christian-Marcel and Berges, J{\"u}rgen and Gasenzer, Thomas and Oberthaler, Markus K.},
    title = "{Observation of universal dynamics in a spinor Bose gas far from equilibrium}",
    eprint = "1805.11881",
    archivePrefix = "arXiv",
    primaryClass = "cond-mat.quant-gas",
    doi = "10.1038/s41586-018-0659-0",
    journal = "Nature",
    volume = "563",
    number = "7730",
    pages = "217--220",
    year = "2018"
}

@article{Erne:2018gmz,
    author = {Erne, Sebastian and B{\"u}cker, Robert and Gasenzer, Thomas and Berges, J{\"u}rgen and Schmiedmayer, J{\"o}rg},
    title = "{Universal dynamics in an isolated one-dimensional Bose gas far from equilibrium}",
    eprint = "1805.12310",
    archivePrefix = "arXiv",
    primaryClass = "cond-mat.quant-gas",
    doi = "10.1038/s41586-018-0667-0",
    journal = "Nature",
    volume = "563",
    number = "7730",
    pages = "225--229",
    year = "2018"
}

@article{Martirosyan:2023mml,
    author = "Martirosyan, Gevorg and Ho, Christopher J. and Etrych, Ji{\v{r}}{\'\i} and Zhang, Yansheng and Cao, Alec and Hadzibabic, Zoran and Eigen, Christoph",
    title = "{Observation of Subdiffusive Dynamic Scaling in a Driven and Disordered Bose Gas}",
    eprint = "2304.06697",
    archivePrefix = "arXiv",
    primaryClass = "cond-mat.quant-gas",
    doi = "10.1103/PhysRevLett.132.113401",
    journal = "Phys. Rev. Lett.",
    volume = "132",
    number = "11",
    pages = "113401",
    year = "2024"
}

@article{Gazo:2023exc,
    author = "Gazo, Martin and Karailiev, Andrey and Satoor, Tanish and Eigen, Christoph and Ga{\l}ka, Maciej and Hadzibabic, Zoran",
    title = "{Universal coarsening in a homogeneous two-dimensional Bose gas}",
    eprint = "2312.09248",
    archivePrefix = "arXiv",
    primaryClass = "cond-mat.quant-gas",
    doi = "10.1126/science.ado3487",
    journal = "Science",
    volume = "389",
    number = "6762",
    pages = "ado3487",
    year = "2025"
}

@article{Chantesana:2018qsb,
    author = "Chantesana, Isara and Pi{\~n}eiro Orioli, Asier and Gasenzer, Thomas",
    title = "{Kinetic theory of nonthermal fixed points in a Bose gas}",
    eprint = "1801.09490",
    archivePrefix = "arXiv",
    primaryClass = "cond-mat.quant-gas",
    doi = "10.1103/PhysRevA.99.043620",
    journal = "Phys. Rev. A",
    volume = "99",
    number = "4",
    pages = "043620",
    year = "2019"
}

@article{Micha:2002ey,
    author = "Micha, Raphael and Tkachev, Igor I.",
    title = "{Relativistic turbulence: A Long way from preheating to equilibrium}",
    eprint = "hep-ph/0210202",
    archivePrefix = "arXiv",
    doi = "10.1103/PhysRevLett.90.121301",
    journal = "Phys. Rev. Lett.",
    volume = "90",
    pages = "121301",
    year = "2003"
}

@article{Baier:2000sb,
    author = "Baier, R. and Mueller, Alfred H. and Schiff, D. and Son, D. T.",
    title = "{'Bottom up' thermalization in heavy ion collisions}",
    eprint = "hep-ph/0009237",
    archivePrefix = "arXiv",
    doi = "10.1016/S0370-2693(01)00191-5",
    journal = "Phys. Lett. B",
    volume = "502",
    pages = "51--58",
    year = "2001"
}

@article{Berges:2013eia,
    author = "Berges, J. and Boguslavski, K. and Schlichting, S. and Venugopalan, R.",
    title = "{Turbulent thermalization process in heavy-ion collisions at ultrarelativistic energies}",
    eprint = "1303.5650",
    archivePrefix = "arXiv",
    primaryClass = "hep-ph",
    doi = "10.1103/PhysRevD.89.074011",
    journal = "Phys. Rev. D",
    volume = "89",
    number = "7",
    pages = "074011",
    year = "2014"
}

@article{Kurkela:2015qoa,
    author = "Kurkela, Aleksi and Zhu, Yan",
    title = "{Isotropization and hydrodynamization in weakly coupled heavy-ion collisions}",
    eprint = "1506.06647",
    archivePrefix = "arXiv",
    primaryClass = "hep-ph",
    reportNumber = "CERN-PH-TH-2015-142",
    doi = "10.1103/PhysRevLett.115.182301",
    journal = "Phys. Rev. Lett.",
    volume = "115",
    number = "18",
    pages = "182301",
    year = "2015"
}

@article{Berges:2015ixa,
    author = "Berges, J. and Boguslavski, K. and Schlichting, S. and Venugopalan, R.",
    title = "{Nonequilibrium fixed points in longitudinally expanding scalar theories: infrared cascade, Bose condensation and a challenge for kinetic theory}",
    eprint = "1508.03073",
    archivePrefix = "arXiv",
    primaryClass = "hep-ph",
    reportNumber = "INT-PUB-15-043",
    doi = "10.1103/PhysRevD.92.096006",
    journal = "Phys. Rev. D",
    volume = "92",
    number = "9",
    pages = "096006",
    year = "2015"
}

@article{Kurkela:2012hp,
    author = "Kurkela, Aleksi and Moore, Guy D.",
    title = "{UV Cascade in Classical Yang-Mills Theory}",
    eprint = "1207.1663",
    archivePrefix = "arXiv",
    primaryClass = "hep-ph",
    reportNumber = "INT-PUB-12-032",
    doi = "10.1103/PhysRevD.86.056008",
    journal = "Phys. Rev. D",
    volume = "86",
    pages = "056008",
    year = "2012"
}

@article{Schlichting:2012es,
    author = "Schlichting, Soeren",
    title = "{Turbulent thermalization of weakly coupled non-abelian plasmas}",
    eprint = "1207.1450",
    archivePrefix = "arXiv",
    primaryClass = "hep-ph",
    doi = "10.1103/PhysRevD.86.065008",
    journal = "Phys. Rev. D",
    volume = "86",
    pages = "065008",
    year = "2012"
}

@article{AbraaoYork:2014hbk,
    author = "Abraao York, Mark C. and Kurkela, Aleksi and Lu, Egang and Moore, Guy D.",
    title = "{UV cascade in classical Yang-Mills theory via kinetic theory}",
    eprint = "1401.3751",
    archivePrefix = "arXiv",
    primaryClass = "hep-ph",
    reportNumber = "CERN-PH-TH-2014-006",
    doi = "10.1103/PhysRevD.89.074036",
    journal = "Phys. Rev. D",
    volume = "89",
    number = "7",
    pages = "074036",
    year = "2014"
}

@article{PineiroOrioli:2015cpb,
    author = "Pi{\~n}eiro Orioli, A. and Boguslavski, K. and Berges, J.",
    title = "{Universal self-similar dynamics of relativistic and nonrelativistic field theories near nonthermal fixed points}",
    eprint = "1503.02498",
    archivePrefix = "arXiv",
    primaryClass = "hep-ph",
    doi = "10.1103/PhysRevD.92.025041",
    journal = "Phys. Rev. D",
    volume = "92",
    number = "2",
    pages = "025041",
    year = "2015"
}

@article{Mueller:1999pi,
    author = "Mueller, Alfred H.",
    title = "{The Boltzmann equation for gluons at early times after a heavy ion collision}",
    eprint = "hep-ph/9909388",
    archivePrefix = "arXiv",
    reportNumber = "CU-TP-950",
    doi = "10.1016/S0370-2693(00)00084-8",
    journal = "Phys. Lett. B",
    volume = "475",
    pages = "220--224",
    year = "2000"
}

@article{Blaizot:2013lga,
    author = "Blaizot, Jean-Paul and Liao, Jinfeng and McLerran, Larry",
    title = "{Gluon Transport Equation in the Small Angle Approximation and the Onset of Bose-Einstein Condensation}",
    eprint = "1305.2119",
    archivePrefix = "arXiv",
    primaryClass = "hep-ph",
    doi = "10.1016/j.nuclphysa.2013.10.010",
    journal = "Nucl. Phys. A",
    volume = "920",
    pages = "58--77",
    year = "2013"
}

@article{DeLescluze:2025jqx,
    author = "De Lescluze, Matisse and Heller, Michal P.",
    title = "{Quasinormal Modes of Nonthermal Fixed Points}",
    eprint = "2502.01622",
    archivePrefix = "arXiv",
    primaryClass = "hep-th",
    doi = "10.1103/tz78-jfbw",
    journal = "Phys. Rev. Lett.",
    volume = "135",
    number = "9",
    pages = "091601",
    year = "2025"
}

@article{DeLescluze:2,
    author = "De Lescluze, Matisse and Heller, Michal P. and Mazeliauskas, Aleksas and Scheihing-Hitschfeld, Bruno and Werthmann, Clemens",
    title = "{Adiabatic hydrodynamization and quasinormal modes of nonthermal attractors}",
    eprint = "2510.15016",
    archivePrefix = "arXiv",
    primaryClass = "hep-ph",
    doi = "10.1103/262r-xh1p",
    journal = "Phys. Rev. Lett.",
    volume = "137",
    pages = "082303",
    year = "2026"
}

@article{Berges:2025ccd,
    author = {Berges, J{\"u}rgen and De Lescluze, Matisse and Denicol, Gabriel S. and Garc{\'i}a-Fari{\~n}a, David and Heller, Michal P. and Preis, Thimo},
    title = "{Far from equilibrium hydrodynamics of nonthermal fixed points}",
    eprint = "2504.18754",
    archivePrefix = "arXiv",
    primaryClass = "hep-th",
    note = "Version 2 (to appear)",
    year = "2025"
}

@article{DuPlessis:2026,
    author = "Du Plessis, Jean F. and Scheihing-Hitschfeld, Bruno and Steinhorst, Rachel",
    title = "{Attractodynamics in 0+1D}",
    eprint = "2607.16393",
    archivePrefix = "arXiv",
    primaryClass = "hep-ph",
    year = "2026"
}

@article{Bjorken:1982qr,
    author = "Bjorken, J. D.",
    title = "{Highly Relativistic Nucleus-Nucleus Collisions: The Central Rapidity Region}",
    doi = "10.1103/PhysRevD.27.140",
    journal = "Phys. Rev. D",
    volume = "27",
    pages = "140--151",
    year = "1983"
}

@article{Alqahtani:2017mhy,
    author = "Alqahtani, Mubarak and Nopoush, Mohammad and Strickland, Michael",
    title = "{Relativistic anisotropic hydrodynamics}",
    eprint = "1712.03282",
    archivePrefix = "arXiv",
    primaryClass = "nucl-th",
    doi = "10.1016/j.ppnp.2018.05.004",
    journal = "Prog. Part. Nucl. Phys.",
    volume = "101",
    pages = "204--248",
    year = "2018"
}

@article{Arnold:2002zm,
    author = "Arnold, Peter Brockway and Moore, Guy D. and Yaffe, Laurence G.",
    title = "{Effective kinetic theory for high temperature gauge theories}",
    eprint = "hep-ph/0209353",
    archivePrefix = "arXiv",
    doi = "10.1088/1126-6708/2003/01/030",
    journal = "JHEP",
    volume = "01",
    pages = "030",
    year = "2003"
}

@article{Arnold:2003rq,
    author = "Arnold, Peter Brockway and Lenaghan, Jonathan and Moore, Guy D.",
    title = "{QCD plasma instabilities and bottom up thermalization}",
    eprint = "hep-ph/0307325",
    archivePrefix = "arXiv",
    doi = "10.1088/1126-6708/2003/08/002",
    journal = "JHEP",
    volume = "08",
    pages = "002",
    year = "2003"
}

@article{Kurkela:2011ti,
    author = "Kurkela, Aleksi and Moore, Guy D.",
    title = "{Thermalization in Weakly Coupled Nonabelian Plasmas}",
    eprint = "1107.5050",
    archivePrefix = "arXiv",
    primaryClass = "hep-ph",
    doi = "10.1007/JHEP12(2011)044",
    journal = "JHEP",
    volume = "12",
    pages = "044",
    year = "2011"
}

@article{Florkowski:2010cf,
    author = "Florkowski, Wojciech and Ryblewski, Radoslaw",
    title = "{Highly-anisotropic and strongly-dissipative hydrodynamics for early stages of relativistic heavy-ion collisions}",
    eprint = "1007.0130",
    archivePrefix = "arXiv",
    primaryClass = "nucl-th",
    doi = "10.1103/PhysRevC.83.034907",
    journal = "Phys. Rev. C",
    volume = "83",
    pages = "034907",
    year = "2011"
}

@article{Romatschke:2003ms,
    author = "Romatschke, Paul and Strickland, Michael",
    title = "{Collective modes of an anisotropic quark gluon plasma}",
    eprint = "hep-ph/0304092",
    archivePrefix = "arXiv",
    doi = "10.1103/PhysRevD.68.036004",
    journal = "Phys. Rev. D",
    volume = "68",
    pages = "036004",
    year = "2003"
}

@article{Bazow:2013ifa,
    author = "Bazow, Dennis and Heinz, Ulrich W. and Strickland, Michael",
    title = "{Second-order (2+1)-dimensional anisotropic hydrodynamics}",
    eprint = "1311.6720",
    archivePrefix = "arXiv",
    primaryClass = "nucl-th",
    doi = "10.1103/PhysRevC.90.054910",
    journal = "Phys. Rev. C",
    volume = "90",
    number = "5",
    pages = "054910",
    year = "2014"
}

@article{Kurkela:2011ub,
    author = "Kurkela, Aleksi and Moore, Guy D.",
    title = "{Bjorken Flow, Plasma Instabilities, and Thermalization}",
    eprint = "1108.4684",
    archivePrefix = "arXiv",
    primaryClass = "hep-ph",
    doi = "10.1007/JHEP11(2011)120",
    journal = "JHEP",
    volume = "11",
    pages = "120",
    year = "2011"
}

@article{Bodeker:2005nv,
    author = {B{\"o}deker, Dietrich},
    title = "{The Impact of QCD plasma instabilities on bottom-up thermalization}",
    eprint = "hep-ph/0508223",
    archivePrefix = "arXiv",
    doi = "10.1088/1126-6708/2005/10/092",
    journal = "JHEP",
    volume = "10",
    pages = "092",
    year = "2005"
}

@article{Boguslavski:2024kbd,
    author = "Boguslavski, Kirill and Lindenbauer, Florian",
    title = "{Soft-gluon exchange matters: Isotropic screening in QCD kinetic theory}",
    eprint = "2407.09605",
    archivePrefix = "arXiv",
    primaryClass = "hep-ph",
    doi = "10.1103/PhysRevD.110.074017",
    journal = "Phys. Rev. D",
    volume = "110",
    pages = "074017",
    year = "2024"
}

@article{Blaizot:2019dut,
    author = "Blaizot, Jean-Paul and Tanji, Naoto",
    title = "{Angular mode expansion of the Boltzmann equation in the small-angle approximation}",
    eprint = "1904.08244",
    archivePrefix = "arXiv",
    primaryClass = "hep-ph",
    doi = "10.1016/j.nuclphysa.2019.121618",
    journal = "Nucl. Phys. A",
    volume = "992",
    pages = "121618",
    year = "2019"
}

@article{Henkel:2010,
	title = {Three-Dimensional Roton Excitations and Supersolid Formation in Rydberg-Excited Bose-Einstein Condensates},
	author = {Henkel, N. and Nath, R. and Pohl, T.},
	eprint = "1001.3250",
	archivePrefix = "arXiv",
	primaryClass = "physics.atom-ph",
	journal = {Phys. Rev. Lett.},
	volume = {104},
	issue = {19},
	pages = {195302},
	numpages = {4},
	year = {2010},
	month = {May},
	publisher = {American Physical Society},
	doi = {10.1103/PhysRevLett.104.195302},
}

@article{Johnson:2010utd,
	author = "Johnson, J. E. and Rolston, S. L.",
	title = "{Interactions between Rydberg-dressed atoms}",
	eprint = "1006.3212",
	archivePrefix = "arXiv",
	primaryClass = "physics.atom-ph",
	doi = "10.1103/PhysRevA.82.033412",
	journal = "Phys. Rev. A",
	volume = "82",
	number = "3",
	pages = "033412",
	year = "2010"
}

@article{Zeiher:2016ynn,
	author = "Zeiher, Johannes and van Bijnen, Rick and Schau{\ss}, Peter and Hild, Sebastian and Choi, Jae-yoon and Pohl, Thomas and Bloch, Immanuel and Gross, Christian",
	title = "{Many-body interferometry of a Rydberg-dressed spin~lattice}",
	eprint = "1602.06313",
	archivePrefix = "arXiv",
	primaryClass = "cond-mat.quant-gas",
	doi = "10.1038/nphys3835",
	journal = "Nature Phys.",
	volume = "12",
	number = "12",
	pages = "1095--1099",
	year = "2016"
}

@article{Weckesser:2024bpd,
	author = "Weckesser, Pascal and Srakaew, Kritsana and Blatz, Tizian and Wei, David and Adler, Daniel and Agrawal, Suchita and Bohrdt, Annabelle and Bloch, Immanuel and Zeiher, Johannes",
	title = "{Realization of a Rydberg-dressed extended Bose-Hubbard model}",
	eprint = "2405.20128",
	archivePrefix = "arXiv",
	primaryClass = "cond-mat.quant-gas",
	doi = "10.1126/science.adq7082",
	journal = "Science",
	volume = "390",
	number = "6775",
	pages = "adq7082",
	year = "2025"
}

@misc{SM,
    note = "See Supplementary Material for the range of validity
of the squeezed kinetic theory, the numerical implementation
of the Fokker--Planck equation, entropy production, and
anisotropic scaling in Rydberg-dressed Bose gases."
    }

@article{Honer:2010zz,
	author = "Honer, Jens and Weimer, Hendrik and Pfau, Tilman and Buchler, Hans Peter",
	title = "{Collective Many-Body Interaction in Rydberg Dressed Atoms}",
	eprint = "1004.2499",
	archivePrefix = "arXiv",
	primaryClass = "cond-mat.quant-gas",
	doi = "10.1103/PhysRevLett.105.160404",
	journal = "Phys. Rev. Lett.",
	volume = "105",
	pages = "160404",
	year = "2010"
}

@article{Balewski:2013ldp,
	author = {Balewski, Jonathan B. and Krupp, Alexander T. and Gaj, Anita and Hofferberth, Sebastian and L{\"o}w, Robert and Pfau, Tilman},
	title = "{Rydberg dressing: Understanding of collective many-body effects and implications for experiments}",
	eprint = "1312.6346",
	archivePrefix = "arXiv",
	primaryClass = "cond-mat.quant-gas",
	doi = "10.1088/1367-2630/16/6/063012",
	journal = "New J. Phys.",
	volume = "16",
	pages = "063012",
	year = "2014"
}

@article{Landau:1936,
	author  = {Landau, L. D.},
	title   = {Kinetic equation for the case of {Coulomb} interaction},
	journal = {Phys. Z. Sowjetunion},
	volume  = {10},
	pages   = {154--164},
	year    = {1936}
}

@book{Lifshitz:1981,
	author = {Lifshitz, E. M. and Pitaevskii, L. P.},
	title = {Physical Kinetics},
	series = {Course of Theoretical Physics}, volume = {10},
	publisher = {Pergamon Press}, year = {1981}
}

@article{Martinez:2010sc,
    author = "Martinez, Mauricio and Strickland, Michael",
    title = "{Dissipative Dynamics of Highly Anisotropic Systems}",
    eprint = "1007.0889",
    archivePrefix = "arXiv",
    primaryClass = "nucl-th",
    doi = "10.1016/j.nuclphysa.2010.08.011",
    journal = "Nucl. Phys. A",
    volume = "848",
    pages = "183--197",
    year = "2010"
}

@article{Mrowczynski:1993qm,
    author = "Mrowczynski, S.",
    title = "{Plasma instability at the initial stage of ultrarelativistic heavy ion collisions}",
    doi = "10.1016/0370-2693(93)91330-P",
    journal = "Phys. Lett. B",
    volume = "314",
    pages = "118--121",
    year = "1993"
}

\newpage
\onecolumngrid
\begin{center}
	\textbf{\large End Matter}
\end{center}
\vspace{5 pt}
\twocolumngrid

\setcounter{equation}{0}
\setcounter{figure}{0}
\renewcommand{\theequation}{E\arabic{equation}}
\renewcommand{\thefigure}{E\arabic{figure}}
\renewcommand{\theHequation}{E\arabic{equation}}
\renewcommand{\theHfigure}{E\arabic{figure}}

\noindent\textbf{Scaling solution}
\vspace{4pt}

\noindent
We derive the attractor and its transient modes following \rfc{DeLescluze:2}. For $L=1$, we insert $f=A(t)\,f_S(w,\pt)$ with $w\equiv G(t)\pz$ into \rf{eq:squeezed}. This is \rf{eq:BMSS} with $B=1$.
Conservation of $N(\pt)=(A/G)\int\dd w\,f_S(w,\pt)/(2\pi)$ requires $G\propto A$, and we set $G=A$ by normalizing $\int\dd w\,f_S/(2\pi)=N(\pt)$. Since $I_a[f]=A\,\tilde I[f_S]$ with $\tilde I[f_S]\equiv\int_\perp\int\frac{\dd w}{2\pi}f_S^2$, \rf{eq:squeezed} becomes
\begin{equation}
	\dot A(f_S+w\,\partial_wf_S)=\lambda\,\tilde I[f_S]\,A^4\,\partial_w^2f_S\,.
\end{equation}
Separating variables with $\dot A=-A^4/(3t_{\rm ref})$ yields $A$, after we introduced the separation constant $t_{ref}>0$. The equation for $A$ becomes linear in terms of the age
\begin{equation}
  T \equiv t_{\rm ref}\,A^{-3}, \qquad
  \frac{dT}{dt} = -3\,t_{\rm ref}\,\frac{\dot A}{A^{4}} = 1 .
  \label{eq:age}
\end{equation}
Hence $T=t+t_*$, with $t_*$ an integration constant, and
$A=(T/t_{\rm ref})^{-1/3}$, which is Eq.~\eqref{eq:exponents}.
The remaining equation for the scaling function is
\begin{equation}
	\label{eq:scalingeq}
	\partial_w(wf_S)=-\kappa\,\partial_w^2f_S\,,\qquad \kappa\equiv3\lambda t_{\rm ref}\,\tilde I[f_S]\,.
\end{equation}
Integrating once, we find that the reflection-symmetric solution with finite moments obeys $wf_S=-\kappa\,\partial_wf_S$, i.e.,
\begin{equation}
	\label{eq:fS}
	f_S(w,\pt)=\sqrt{\frac{2\pi}{\kappa}}\,N(\pt)\,e^{-w^2/2\kappa}\,.
\end{equation}
Self-consistency, $\tilde I[f_S]=\sqrt{\pi}\,\kappa^{-1/2}\int_\perp N^2$, fixes $\kappa^{3/2}=\varpi\,t_{\rm ref}$. The longitudinal width is $\langle p_z^2\rangle=\kappa/A^2$, so that
\begin{equation}
  \langle p_z^2\rangle^{3/2} = \kappa^{3/2}A^{-3}
  = \varpi\, t_{\rm ref}\,A^{-3} = \varpi\,T .
\end{equation}
Together with Eq.~\eqref{eq:age}, this is Eq.~\eqref{eq:clock}, and inserting
$\langle p_z^2\rangle$ into $f=A f_S$ gives Eq.~\eqref{eq:static}. Note that the scale
$t_{\rm ref}$ drops out.

\vspace{6 pt}
\noindent\textbf{Transient modes}
\vspace{4pt}

\noindent
We linearize at fixed $w$, $f=A\,[f_S+\delta\,A^{\Omega}f_\Omega(w,\pt)]$. Using $\dot A/A=-A^3/(3t_{\rm ref})$, the first-order terms of \rf{eq:squeezed} give
\begin{equation}
	\label{eq:qnm}
	\Omega f_\Omega=-f_\Omega-w\,\partial_wf_\Omega-\kappa\,\partial_w^2f_\Omega-\kappa\,\frac{\tilde I_\Omega}{\tilde I[f_S]}\,\partial_w^2f_S\,,
\end{equation}
where $\tilde I_\Omega\equiv2\int_\perp\int\frac{\dd w}{2\pi}f_Sf_\Omega$ is the response of the diffusion coefficient. Under \rf{eq:map}, $A$ is the same function of $\tau$ for Bjorken flow, and \rf{eq:qnm} is the eigenvalue problem of \rfc{DeLescluze:2}, here with arbitrary $\pt$ dependence.

In terms of $x\equiv w/\sqrt{2\kappa}=\pz/\sqrt{2\vz}$, the Hermite functions are eigenfunctions of the homogeneous part, $(1+w\partial_w+\kappa\partial_w^2)\,e^{-x^2}H_m(x)=-m\,e^{-x^2}H_m(x)$, where $H_m(x)=(-1)^me^{x^2}\partial_x^me^{-x^2}$, while $\kappa\,\partial_w^2f_S=\tfrac12f_SH_2(x)$. Hence each component of $f_\Omega/f_S=\sum_m\epsilon_m(\pt)H_m(x)$ decays with $\Omega=m$, except that the diffusion coefficient feeds back on the $H_2$ component through
\begin{equation}
\begin{split}
	\frac{\tilde I_\Omega}{\tilde I[f_S]}&=2\sum_nb_n\,\bar\epsilon_{2n}\,,\\
	b_n&\equiv\frac{\int\dd x\,e^{-2x^2}H_{2n}(x)}{\int\dd x\,e^{-2x^2}}=(-1)^n(2n-1)!!\,,
\end{split}
\end{equation}
where $\bar\epsilon\equiv\int_\perp N^2\epsilon/\int_\perp N^2$. Odd $m$ are excluded by reflection symmetry. For $f_\Omega/f_S=\epsilon(\pt)H_2$, \rf{eq:qnm} reads $\Omega\epsilon=2\epsilon+\bar\epsilon$, which allows either $\Omega=3$ with $\pt$-independent $\epsilon$ or $\Omega=2$ with $\bar\epsilon=0$. The even modes are thus
\begin{align}
	\label{eq:modes}
	\frac{f_\Omega}{f_S}&=\epsilon(\pt)H_{2n}(x)-\frac{b_n\bar\epsilon}{\Omega-3}H_2(x)\,,&\Omega&=2n\neq2\,,\nonumber\\
	\frac{f_\Omega}{f_S}&=H_2(x)\,,&\Omega&=3\,,\\
	\frac{f_\Omega}{f_S}&=c(\pt)H_2(x)\,,\quad \textstyle\int_\perp N^2c=0\,,&\Omega&=2\,.\nonumber
\end{align}
The $H_2$ term in the first line accounts for the feedback of non-Gaussianity on diffusion. For $n=0$, these are the zero modes $\epsilon=\delta N/N$, the only modes that change $N(\pt)$, with the $H_2$ term reflecting the change of $\varpi$ in \rf{eq:clock}. The $\Omega=3$ mode is $\partial f/\partial t_*$, a shift of the age $T$. The $\Omega=2$ modes are $\pt$-dependent variations of the longitudinal variance. Since they leave $I_a$ unchanged at linear order, no feedback shifts their eigenvalue. They decay slowest, $\propto A^2\propto T^{-2/3}$, and govern the restoration of longitudinal-transverse factorization. For $\pt$-independent $\epsilon$, \rf{eq:modes} reduces to the spectrum $\Omega=0,3,4,6,\ldots$ of \rfc{DeLescluze:2}, whose $H_2$ mode carries the background transverse profile.

\begin{figure}[t]
    \centering
    \includegraphics[width=0.8\linewidth]{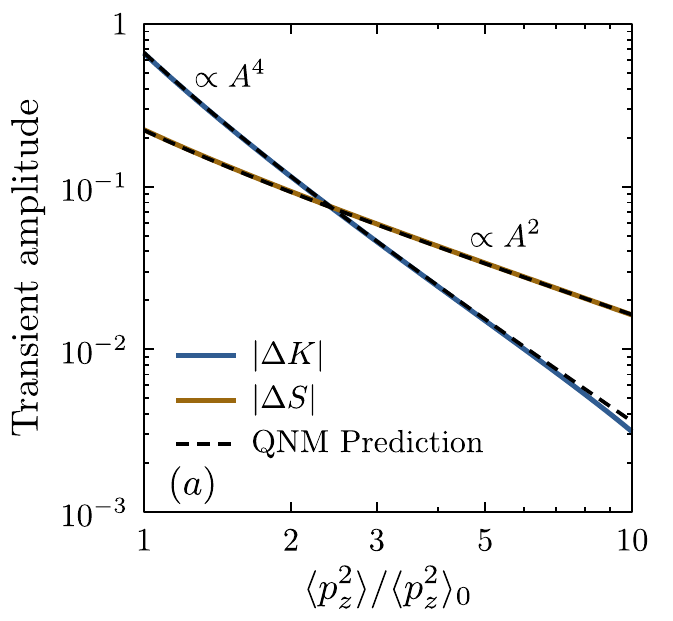}
    \caption{Relaxation towards the nonexpanding NTFP for the box initial condition of Fig.~\ref{fig:static}(b) ($\xi_0=10^4$). Solid lines show the absolute values of the excess kurtosis $\Delta K=M_{4,2}M_{0,2}/M_{2,2}^2-3$ and the relative variance 
    difference $\Delta S=M_{2,4}M_{0,2}/(M_{0,4}M_{2,2})-1$
    obtained with the full collision kernel. Dashed lines show
    the corresponding quasinormal-mode predictions obtained in the squeezed limit.}
    \label{fig:endmatter}
\end{figure}

\begin{figure*}[t]
    \centering
    \panel[width=0.33\linewidth]{(a)}{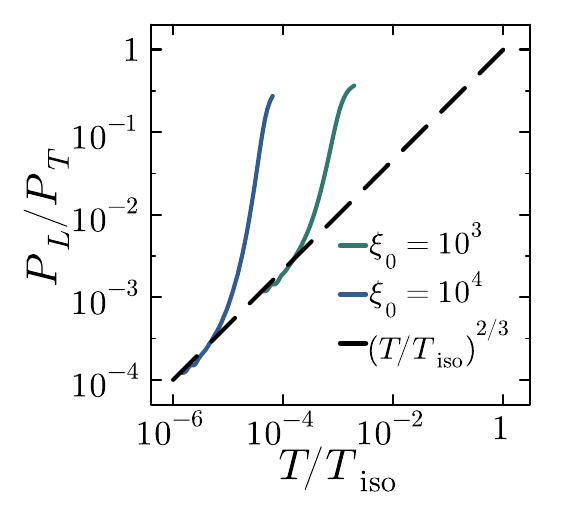}\hfill
    \panel[width=0.33\linewidth]{(b)}{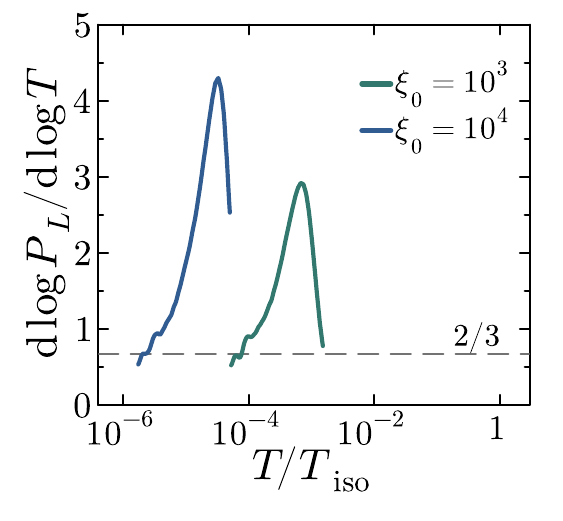}\hfill
    \panel[width=0.33\linewidth]{(c)}{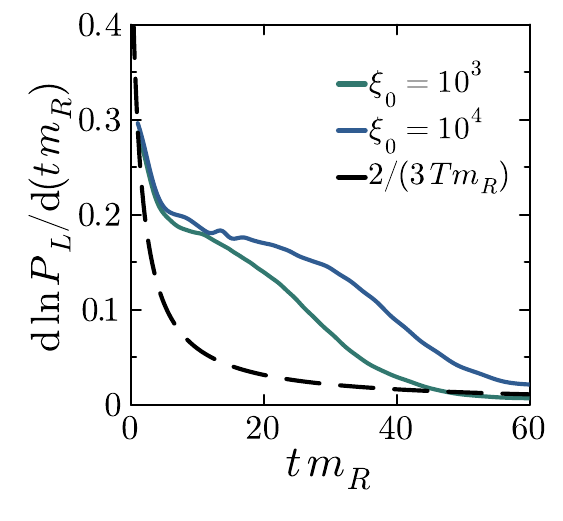}
    \caption{Classical-statistical simulations of nonexpanding $\lambda\phi^4$ theory from squeezed Gaussian initial states. (a) Pressure ratio, (b) local exponent and (c) growth rate of the longitudinal pressure. Dashed lines show the scaling solution with the same initial anisotropy and early growth, which defines $T_{\rm iso}$. In (c) the dashed line is drawn for $\xi_0=10^3$. In contrast to \rff{fig:static}, the system does not follow the scaling solution.}
\label{fig:scalar_css}
\end{figure*}

\emph{Mode spectrum.}
To probe the spectrum $\Omega=0,2,3,4,6,8,\ldots$, we consider the excess kurtosis $\Delta K$ and the relative variance difference $\Delta S$, defined as
\begin{equation}
    \Delta K\equiv\frac{M_{4,2}M_{0,2}}{M_{2,2}^2}-3,
    \qquad
    \Delta S\equiv\frac{M_{2,4}M_{0,2}}{M_{0,4}M_{2,2}}-1.
\end{equation}
Writing $f=f_{\rm FP}+\delta f$ and expanding to linear order, we obtain
\begin{align}
    \Delta K &=
    \frac{1}{4M_{0,2}}\int_{\vp}\pt^2 H_4(x)\,\delta f,
    \\
    \Delta S &=
    \frac{1}{2}\int_{\vp}
    \left(\frac{\pt^4}{M_{0,4}}-\frac{\pt^2}{M_{0,2}}\right)
    H_2(x)\,\delta f.
\end{align}
Expanding $\delta f$ in quasinormal modes, the orthogonality of the Hermite polynomials implies that $\Delta K$ isolates the $\Omega=4$ modes. Similarly, $\Delta S$ isolates the $\Omega=2$ modes, since all $H_2$ contributions with $\pt$-independent coefficients in $\delta f/f_{\rm FP}$ cancel. We therefore expect $\Delta K\propto A^4$ and $\Delta S\propto A^2$.

Figure~\ref{fig:endmatter} tests these predictions (dashed lines) against the numerical evolution under the full collision kernel~\eqref{eq:kinetic} for the same initial condition as in Fig.~\ref{fig:static}(b). Both decay laws are well reproduced. By the hydrodynamic equivalence~\rf{eq:map}, the same QNM decay laws would then also apply to the expanding attractor, with $A$ evaluated at the mapped time $t(\tau)$.

\vspace{6 pt}
\noindent\textbf{Classical-statistical simulations of real scalar fields}

\noindent
In the main text, we argued that the scalar $\lambda \phi^4$ theory does not exhibit an anisotropic scaling regime because of its rapid isotropization. To corroborate this argument, we perform classical-statistical simulations of a real scalar field with potential
$V(\phi) = \tfrac12m^2\phi^2+\tfrac{\lambda_\phi}{4!}\phi^4$ in a nonexpanding, periodic
box. In practice, this amounts to solving the classical Klein--Gordon equation for an ensemble of initial conditions sampled from a probability distribution determined by the initial state, and averaging over the resulting trajectories~\cite{Berges:2014bba,Berges:2015ixa}.
For the initial states considered in this work, the initial field $\phi$ and its conjugate momentum $\pi=\partial_t\phi$ are sampled from a Gaussian ensemble with vanishing means and two-point correlations,
\begin{equation}
\langle|\phi_{\vec p}|^2\rangle_{\mathrm{in}}
=
\frac{V}{\omega^{\mathrm{in}}_{\vec p}}\Big(f_{\mathrm{in}} + \frac12\Big),\quad
\langle|\pi_{\vec p}|^2\rangle_{\mathrm{in}}
=
V\omega^{\mathrm{in}}_{\vec p}\Big(f_{\mathrm{in}} + \frac12\Big),
\label{eq:css_init}
\end{equation}
where $V$ is the volume and $f_{\mathrm{in}}$ the gaussian initial occupation number distribution of \rf{eq:ICsims}. We take $\sigma=3\,m_R$ in units of the vacuum renormalized mass $m_R$, $A_0=\sqrt{\xi_0}\,A/\lambda_\phi$, $A=100$.
The transverse distribution
$N(\pt)$ is then the same for all $\xi_0$. The initial dispersion relation $\omega^{\mathrm{in}}_{\vec p}=(\vec p^{\,2}+M^2)^{1/2}$ incorporates the self-consistent one-loop effective mass $M$ of the initial state, while the bare mass $m$ is fixed by $m_R$.
At fixed $A$, the classical evolution does not depend on $\lambda_\phi$, which we
choose sufficiently small, $\lambda_\phi=10^{-6}$ and $10^{-7}$ for $\xi_0=10^3$ and $10^4$, respectively, so that the vacuum $1/2$ contribution is negligible.

To solve the evolution equations, we use a leapfrog scheme on lattices with $96^2\times1056$ ($96^2\times3360$) sites, spacings $a_\perp m_R=0.15$ ($0.1$) and $a_zm_R=0.3$, and time step $0.1\,a_\perp$ for $\xi_0=10^3$ ($10^4$), and average over $N_r = 4$ realizations. We extract the longitudinal and transverse kinetic pressures from the field gradients,
\begin{equation}
P_L=\langle(\partial_z\phi)^2\rangle,\qquad
P_T=\tfrac12\langle(\nabla_{\!\perp}\phi)^2\rangle,
\label{eq:css_pressures}
\end{equation}
where $\langle\cdot\rangle$ denotes a spatial and ensemble average over the sampled classical trajectories. In the quasiparticle picture, these quantities correspond to $\int_{\vec p}\pz^2f/\omega_{\vec p}$ and $\int_{\vec p}\pt^2f/(2\omega_{\vec p})$, respectively. The kinetic pressures do not include the contribution from the interaction energy, which enters both pressures equally and is expected to be small in the weakly interacting regime considered here.

To repeat the analysis of \rff{fig:static} for these simulations, we need the classical-statistical-simulation analogs of $\xi^{-1}$ and $\Tiso$. As a measure of the inverse anisotropy we use $P_L/P_T$, which, like $\xi^{-1}$, equals one at isotropy. The definitions of $P_L$ and $P_\perp$ carry an additional weight $1/\omega_{\vec p}$ compared to $\langle\pz^2\rangle$ and $\langle\pt^2\rangle$. For $\xi\gg1$, however, $\omega_{\vec p}$ depends mainly on $\pt$, such that the weight merely changes $\xi^{-1}$ by a constant factor if $N(\pt)$ is conserved. This means that the scaling $P_L/P_T\propto T^{2/3}$ will remain unaffected if there is anisotropic scaling. In the main text, $\Tiso$ is the age at which the scaling law $\xi^{-1}=(T/\Tiso)^{2/3}$ extrapolates to isotropy. For these simulations we determine it from the scaling trajectory that starts like the simulation,

\begin{equation}
\frac{P_L}{P_T}=\left(\frac{T}{\Tiso}\right)^{2/3},\qquad
\Tiso=t_*\left(\frac{P_T}{P_L}\right)^{3/2}_{t=0},
\label{eq:css_scaling}
\end{equation}
where $T=t+t_*$ and $t_*$ is fixed by requiring the same growth of $P_L$ as in the simulation up to $t\,m_R=2$.

Figure~\ref{fig:scalar_css}(a) shows that the simulations leave the anticipated scaling trajectory almost immediately, and that the curves for different $\xi_0$ do not collapse, in contrast to \rff{fig:static}(a). Figure~\ref{fig:scalar_css}(b) shows that the local exponent of $P_L$ rises far above $2/3$ and has no plateau, and its maximum grows with $\xi_0$. Finally, we show that the broadening is close to exponential: for $\xi_0=10^4$ the growth rate $\dd\ln P_L/\dd(t\,m_R)$, shown in Fig.~\ref{fig:scalar_css}(c), decreases only from $0.20$ to $0.15$ between $t\,m_R=5$ and $28$, while $P_L$ grows by a factor of about $60$. On the scaling solution it would fall as $1/T$. For $\xi_0=10^3$ ($10^4$) the ratio $P_L/P_T$ reaches $0.2$ at $T/T_{\rm iso}\simeq10^{-3}$ ($5\times10^{-5}$). For the initial conditions studied, the anisotropy is thus lost before a scaling regime can form.

\begin{widetext}
\begin{center}
\textbf{Supplementary Material}
\end{center}

\setcounter{equation}{0}
\setcounter{figure}{0}

\renewcommand{\theequation}{S\arabic{equation}}
\renewcommand{\thefigure}{S\arabic{figure}}
\renewcommand{\thetable}{S\arabic{table}}
\renewcommand{\thesection}{S\arabic{section}}

\renewcommand{\theHequation}{S\arabic{equation}}
\renewcommand{\theHfigure}{S\arabic{figure}}

\setcounter{secnumdepth}{1}

\section{Range of validity of the squeezed kinetic theory}

The equivalence between expanding and nonexpanding systems established in Eq.~\eqref{eq:map} relies on the dominance of longitudinal momentum diffusion. 
Here we estimate the corrections to this approximation and discuss the conditions under which it can be realized in an overoccupied gluon plasma.

For this purpose, we introduce the characteristic longitudinal and transverse momentum scales 
\begin{equation}
    Q_z^2=\langle\pz^2\rangle, \qquad Q_\perp^2=\frac{1}{2}\langle\pt^2\rangle,
\end{equation}
such that $\xi=Q_\perp^2/Q_z^2$, and denote the typical occupancy at these scales by $f_h$. For a highly anisotropic distribution, $Q_z\ll Q_\perp$, the collision integrals entering Eq.~\eqref{eq:kinetic} scale as
\begin{equation}
    I_a\sim f_h^2 Q_\perp^2 Q_z,
    \qquad
    I_b\sim f_h Q_\perp Q_z.
\end{equation}
The suppression of transverse diffusion relative to longitudinal diffusion follows directly from the separation of momentum scales,
\begin{equation}
    \frac{\nabla_\perp^2 f}{\partial_{\pz}^2 f}
    \sim\frac{Q_z^2}{Q_\perp^2}
    =\frac{1}{\xi}.
\end{equation}
The term proportional to $I_b$ exhibits the same suppression. Indeed, since $|\vp|\sim Q_\perp$, we have
\begin{equation}
    \frac{I_b\,\nabla_{\vp}\cdot
    \left(\hat{\vp}f^2\right)}
    {I_a\,\partial_{\pz}^2 f}
    \sim
    \frac{I_b f_h Q_z^2}{I_a Q_\perp}
    \sim\frac{1}{\xi}.
\end{equation}
Thus the full collision kernel reduces to longitudinal momentum diffusion up to corrections of relative order $1/\xi$.

This power counting applies to the bulk of the distribution, where $|\vp|\sim Q_\perp$. In the deep infrared (IR), however, the term proportional to $I_b$ can become comparable to diffusion even for $\xi\gg1$, leading to the formation of an isotropic $1/p$ core.

Figure~\ref{fig:IRcore} illustrates this phenomenon for the same evolution considered in Fig.~\ref{fig:static}(b). While the distribution remains strongly anisotropic at $\pt\sim\sigma$, it becomes increasingly isotropic at small momenta.
Remarkably, however, the presence of this isotropic core does not prevent the emergence of NTFP behavior, provided that the observables (moments) we consider are sufficiently insensitive to the IR.

\begin{figure}[t]
    \centering
    \panel[width=0.49\linewidth]{(a)}{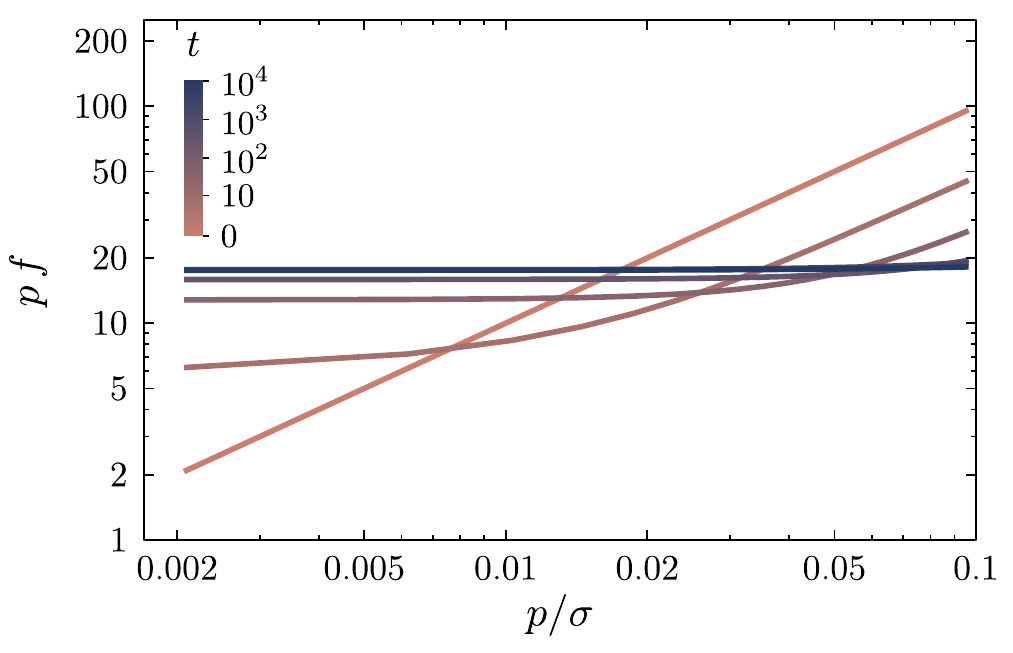}\hfill
    \panel[width=0.49\linewidth]{(b)}{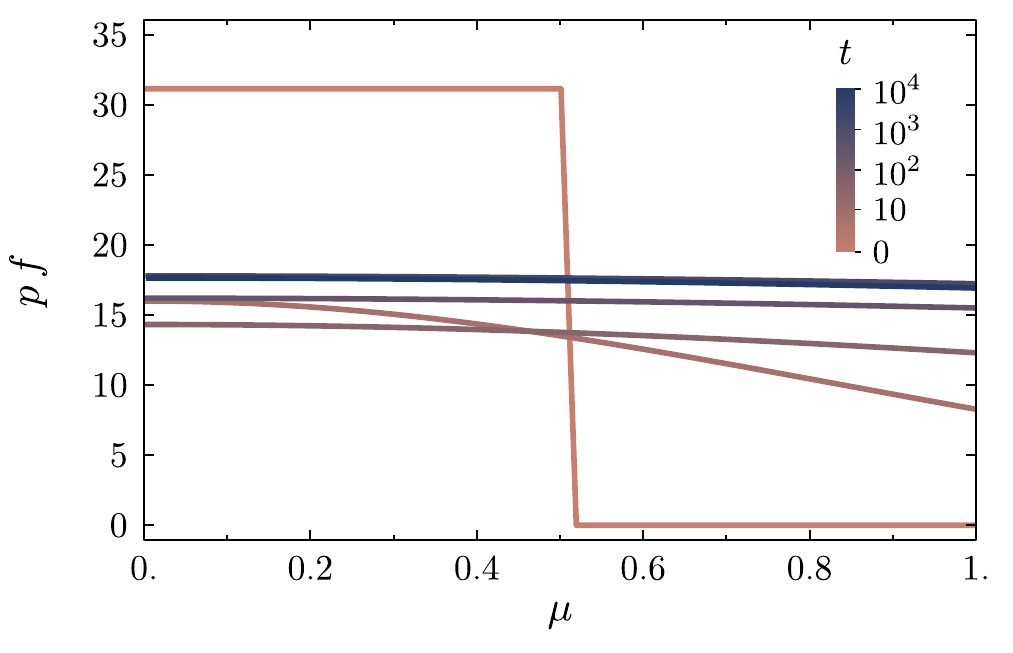}
   \caption{Formation of the isotropic infrared core for the same nonexpanding evolution as in  Fig.~\ref{fig:static}(b). The rescaled distribution $pf$ is shown at successive times as a function of (a) $p/\sigma$ at fixed $\mu=0$ and (b) $\mu$ at fixed $p/\sigma=0.03$.}
    \label{fig:IRcore}
\end{figure}

Finally, let us note that an additional constraint on the achievable anisotropy follows from the small-angle approximation underlying Eq.~\eqref{eq:kinetic}. For a highly anisotropic distribution, the screening momentum $m_D$ must be small compared with the momentum scales $Q_z$ and $Q_\perp$. Therefore, using $m_D^2\sim g^2 I_b$, we have that
\begin{equation}
    \frac{m_D^2}{Q_z^2}
    \sim g^2 f_h\sqrt{\xi}\ll1.
\end{equation}
Combining this requirement with the validity conditions for the squeezed-limit and overoccupancy approximations yields the parametric window
\begin{equation}
1\ll\xi\ll(g^2 f_h)^{-2},
\qquad f_h\gg1.
\end{equation}
Thus, at fixed coupling and occupancy, the validity of the small-angle approximation imposes an upper bound on the anisotropy.
While increasing the anisotropy improves the squeezed approximation, it simultaneously restricts the applicability of the small-angle approximation. In particular, the limit $\xi_0\to\infty$ discussed in the main text requires a simultaneous weak-coupling/infinite occupation limit such that  $g^2f_h\sqrt{\xi_0}\ll1$.

\section{Numerical implementation of the Fokker--Planck equation}
Here, we provide details about the numerical simulations presented in the main text. For convenience, we recall the Fokker--Planck kinetic equation,
\begin{equation}
    \label{eq:FPSupplementary}
    \partial_\tau f-H\,\pz\,\partial_{\pz}f
    =
    \lambda\,\nabla_{\vp}\cdot
    \left(I_a\nabla_{\vp}f
    +I_b\,\frac{\vp}{|\vp|}\,f^2\right),
\end{equation}
where $H=\partial_\tau\log L(\tau)$ and
\begin{equation}
    I_a=\int \frac{d^3p}{(2\pi)^3} f^2,
    \qquad
    I_b=2\int\frac{d^3p}{(2\pi)^3} \frac{f}{|\vp|}.
\end{equation}

We solve Eq.~\eqref{eq:FPSupplementary} in spherical momentum coordinates $(p,\theta,\phi)$. Exploiting axial symmetry and reflection symmetry under $\pz\to-\pz$, we restrict the computational domain to $p=|\vp|\in[0,p_{\rm max}]$ and $\mu=\cos\theta \in[0,1]$.
At the boundaries of this domain, we impose
\begin{equation}
\left.\partial_\mu f\right|_{\mu=0}=0,\qquad 
\lim_{\mu\to1}(1-\mu^2)\,\partial_\mu f=0,\qquad
\lim_{p\to0}pf<\infty,\qquad 
f(p_{\rm max})=0.
\end{equation}
The angular boundary conditions follow from reflection symmetry and regularity along the longitudinal axis. The infrared boundary condition allows for the formation of a $1/p$ core in the distribution.

We partition the $(p,\mu)$ domain into $300\times300$ cells, each represented by a single grid point. In the radial direction, we use a nonuniform grid with enhanced resolution at small momenta. In the angular direction, the distribution is concentrated within a narrow region of width $\sim\xi^{-1/2}$ around $\mu=0$. To account for this, we employ an adaptive angular grid whose spacing is adjusted at each time step to ensure that the region $\mu\lesssim\xi(\tau)^{-1/2}$ remains well resolved throughout the evolution.

For the time evolution, we employ a semi-implicit finite-volume method that updates the particle content of each cell according to the net flux across its boundaries. Each time step consists of successive updates in the angular and radial directions, during which the collision integrals $I_a$ and $I_b$ are held fixed. 
As a consistency check, we verify that the energy conservation equation,  
\begin{equation}
    \partial_\tau\epsilon+H(\epsilon+P_L)=0,
\end{equation}
is satisfied to within $0.02\%$, where $\epsilon$ and $P_L$ denote the energy density and longitudinal pressure, respectively.

\section{Entropy production in the squeezed kinetic theory}
Here, we show that entropy production is intrinsic to the evolution along the anisotropic NTFP and that longitudinal expansion introduces no additional source of entropy.

Consider the bosonic entropy density
\begin{equation}
    s[f]=\int_{\vp}\mathcal{H}[f],\qquad
    \mathcal{H}[f]=(1+f)\log(1+f)-f\log f.
\end{equation}
In the absence of expansion, the NTFP solution \eqref{eq:static} depends on time only through the longitudinal variance $\vz$. Using $\vz=(\varpi T)^{2/3}$ and $T=t+t_*$, we obtain
\begin{equation}
    \partial_t f
    =-\frac{f}{3T}\left(1-\frac{\pz^2}{\vz}\right)
    =-\frac{1}{3T}\partial_{\pz}(\pz f).
\end{equation}
The entropy production rate along the attractor is therefore
\begin{align}
    \partial_t s[f]
    &=-\frac{1}{3T}\int_{\vp}
    \left(f\mathcal{H}'[f]+\pz\partial_{\pz}\mathcal{H}[f]\right)=\frac{1}{3T}\int_{\vp}
    \left(\mathcal{H}[f]-f\mathcal{H}'[f]\right)
    =\frac{1}{3T}\int_{\vp}\log(1+f)>0,
\end{align}
implying that the NTFP is intrinsically entropy-producing.

To examine the effect of longitudinal expansion, we track the entropy per unit comoving volume. Let $f$ denote the expanding solution related to a nonexpanding solution $F$ by \rf{eq:map}. Changing variables to $q_z=L(\tau)\pz$, we find
\begin{equation}
    L(\tau)s[f]
    =\int\frac{\dd^2\pt\,\dd q_z}{(2\pi)^3}
    \mathcal{H}\left[F(t(\tau),q_z,\pt)\right]
    =s[F(t(\tau))].
\end{equation}
Hence, for arbitrary longitudinal expansion, the comoving entropy density coincides with the entropy density of the equivalent nonexpanding system.

\section{Anisotropic scaling in Rydberg-dressed Bose gases}

\subsection{Microscopic kinetic theory}
We consider a three-dimensional gas of bosons of mass $M$, confined in a box trap to ensure approximate spatial homogeneity [Fig.~\ref{fig:rydberg}(a)]. The atomic ground state $|g\rangle$ is coupled to a Rydberg state $|r\rangle$ via an intermediate state $|e\rangle$ by two laser fields with Rabi frequencies $\Omega_{ge}$ and $\Omega_{er}$ [Fig.~\ref{fig:rydberg}(b)]. For large intermediate-state detuning $|\Delta_e|\gg\Omega_{ge},\Omega_{er}$, the state $|e\rangle$ can be adiabatically eliminated, yielding an effective two-level description with Rabi frequency $\Omega\simeq\Omega_{ge}\Omega_{er}/(2|\Delta_e|)$ and detuning $\Delta$ (including light shifts). In the weak-dressing regime, $\Omega\ll|\Delta|$, the resulting two-body interaction takes the form
\begin{equation}
	V(\vec r)=g_{\mathrm{c}}\,\delta^{(3)}(\vec r)+U(r)\,,\qquad U(r)=\frac{U_0}{1+(r/R_c)^6}\,,
\end{equation}
where the first term describes the usual contact interaction, while the second is the soft-core potential induced by Rydberg dressing [Fig.~\ref{fig:rydberg}(c)]. We consider the repulsive case, for which the interaction strength and characteristic range are given by $U_0\simeq\Omega^4/(8|\Delta|^3)$ and $R_c=(C_6/2|\Delta|)^{1/6}$, respectively, with $C_6>0$ the van der Waals coefficient of the Rydberg state. Both quantities are tunable through the dressing parameters~\cite{Henkel:2010,Johnson:2010utd}. The pairwise interaction description is justified when the expected number of Rydberg excitations within a blockade volume is much smaller than unity. At higher densities, collective blockade effects lead to nonadditive many-body interactions~\cite{Honer:2010zz,Balewski:2013ldp}. We return to this constraint below when discussing the conditions for experimental realization. 

\begin{figure}[t]
	\centering
	\includegraphics[width=0.8\textwidth]{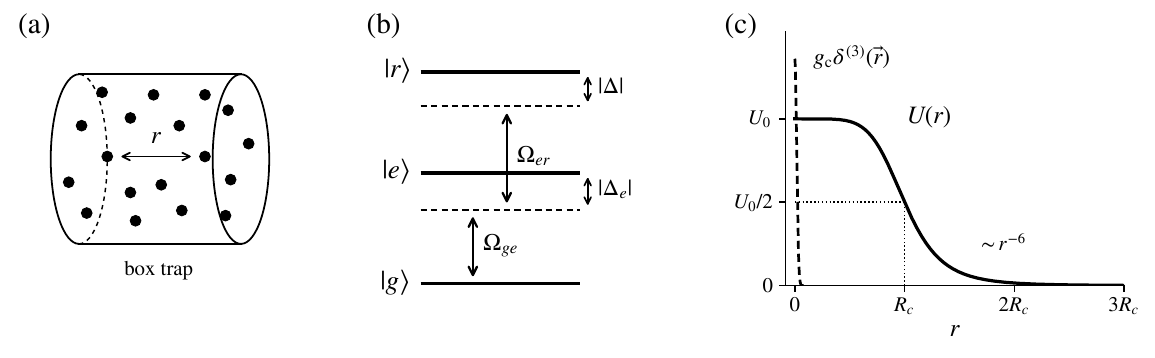}
	\caption{Schematic of a Rydberg-dressed Bose gas. (a) Three-dimensional gas confined in a box trap. (b) Two laser fields couple the ground state $|g\rangle$ to the Rydberg state $|r\rangle$ via an intermediate state $|e\rangle$, with Rabi frequencies $\Omega_{ge}$ and $\Omega_{er}$. For large intermediate-state detuning $|\Delta_e|$, the state $|e\rangle$ can be adiabatically eliminated, yielding an effective two-level system with Rabi frequency $\Omega\simeq\Omega_{ge}\Omega_{er}/(2|\Delta_e|)$ and two-photon detuning $\Delta$ (including light shifts). (c) Background contact interaction (dashed, represented schematically by a narrow peak) and Rydberg-induced soft-core potential (solid), whose strength $U_0$ and range $R_c$ are controlled by the effective dressing parameters $\Omega$ and $\Delta$.}
	\label{fig:rydberg}
\end{figure}

We characterize the momentum distribution by its longitudinal and transverse widths, $\sigma_z\equiv\vz^{1/2}$ and $\sigma_\perp\equiv\langle\pt^2\rangle^{1/2}$, and consider the hierarchy $R_c^{-1}\ll\sigma_z\ll\sigma_\perp$. The first inequality ensures that the characteristic momentum transfer induced by the soft-core interaction is small compared with the longitudinal width, while the second characterizes the squeezed regime. We consider a gas without a condensate and with longitudinal reflection symmetry. We assume large occupancies, $f\gg1$, in the momentum region relevant for soft scattering, but sufficiently weak interactions that occupation-enhanced loop corrections remain perturbative (weak wave turbulence)~\cite{PineiroOrioli:2015cpb,Chantesana:2018qsb}.

At leading order in the interaction strength (Born approximation), the four-point vertex is determined by the Fourier transform of the interaction potential, $\tilde V(q)=g_{\mathrm{c}}+\tilde U(q)$. Higher-order corrections can, however, renormalize the scattering vertex, particularly in the presence of large occupancies. The leading one-loop corrections arise in the $s$-, $t$-, and $u$-channels, with channel momenta $\vec q_s=\vp_1+\vp_2$, $\vec q_t=\vp_1-\vp_3$, and $\vec q_u=\vp_1-\vp_4$, respectively [Fig.~\ref{fig:rydbergDiagrams}(a)]. We denote their magnitudes by $q_i=|\vec q_i|$.

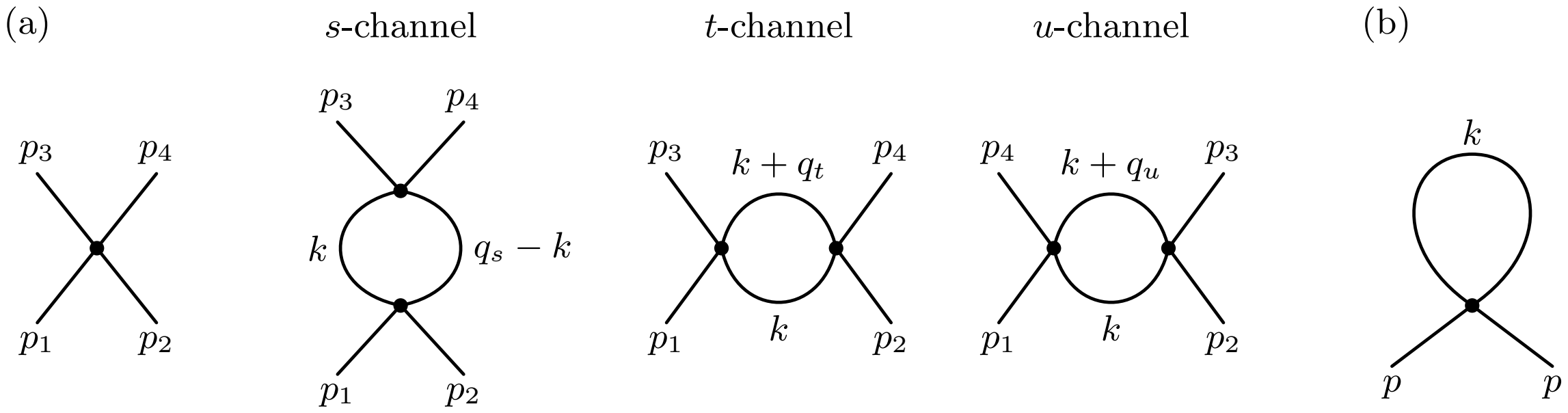
\begin{figure}[t]
	\centering
	\resizebox{0.85\textwidth}{!}{%
		\begin{tikzpicture}[
			line width=0.8pt,
			line cap=round,
			line join=round,
			every node/.style={font=\small,inner sep=2pt}
			]
			
			\node[anchor=west] at (-0.9,1.95) {(a)};
			\node[anchor=west] at (10.95,1.95) {(b)};
			
			\begin{scope}[xshift=0cm]
				\draw (-0.52,-0.65) -- (0,0) -- (0.52,0.65);
				\draw (0.52,-0.65) -- (0,0) -- (-0.52,0.65);
				\fill (0,0) circle[radius=1.8pt];
				
				\node[below] at (-0.52,-0.65) {$p_1$};
				\node[below] at (0.52,-0.65) {$p_2$};
				\node[above] at (-0.52,0.65) {$p_3$};
				\node[above] at (0.52,0.65) {$p_4$};
			\end{scope}
			
			\begin{scope}[xshift=2.65cm]
				\node at (0,1.95) {$s$-channel};
				
				\draw (-0.55,-1.10) -- (0,-0.50) -- (0.55,-1.10);
				\draw (-0.55,1.10) -- (0,0.50) -- (0.55,1.10);
				\draw (0,-0.50) .. controls (-0.70,-0.36) and (-0.70,0.36) .. (0,0.50);
				\draw (0,-0.50) .. controls (0.70,-0.36) and (0.70,0.36) .. (0,0.50);
				\fill (0,-0.50) circle[radius=1.8pt];
				\fill (0,0.50) circle[radius=1.8pt];
				
				\node[below] at (-0.55,-1.10) {$p_1$};
				\node[below] at (0.55,-1.10) {$p_2$};
				\node[above] at (-0.55,1.10) {$p_3$};
				\node[above] at (0.55,1.10) {$p_4$};
				\node[left] at (-0.55,0) {$k$};
				\node[right] at (0.55,0) {$q_s-k$};
			\end{scope}
			
			\foreach \shift/\channel/\outleft/\outright in
			{5.95/t/3/4,8.85/u/4/3}{
				\begin{scope}[xshift=\shift cm]
					\node at (0,1.95) {$\channel$-channel};
					
					\draw (-0.98,-0.65) -- (-0.50,0) -- (-0.98,0.65);
					\draw (0.98,-0.65) -- (0.50,0) -- (0.98,0.65);
					\draw (-0.50,0) .. controls (-0.36,0.63) and (0.36,0.63) .. (0.50,0);
					\draw (0.50,0) .. controls (0.36,-0.63) and (-0.36,-0.63) .. (-0.50,0);
					\fill (-0.50,0) circle[radius=1.8pt];
					\fill (0.50,0) circle[radius=1.8pt];
					
					\node[below] at (-0.98,-0.65) {$p_1$};
					\node[below] at (0.98,-0.65) {$p_2$};
					\node[above] at (-0.98,0.65) {$p_{\outleft}$};
					\node[above] at (0.98,0.65) {$p_{\outright}$};
					\node[above] at (0,0.50) {$k+q_{\channel}$};
					\node[below] at (0,-0.50) {$k$};
				\end{scope}
			}
			
			\begin{scope}[xshift=12.0cm]
				\draw (-0.70,-1.03) -- (0,-0.50) -- (0.70,-1.03);
				\draw (0,-0.50)
				.. controls (-0.76,0.02) and (-0.59,0.82) .. (0,0.82)
				.. controls (0.59,0.82) and (0.76,0.02) .. (0,-0.50);
				\fill (0,-0.50) circle[radius=1.8pt];
				
				\node[below] at (-0.70,-1.03) {$p$};
				\node[below] at (0.70,-1.03) {$p$};
				\node[above] at (0,0.82) {$k$};
			\end{scope}
			
		\end{tikzpicture}%
	}
\caption{Leading perturbative corrections to the kinetic description. (a) Tree-level four-point vertex and one-loop corrections in the $s$-, $t$-, and $u$-channels. The internal momenta flow upwards in the $s$-channel and clockwise in the $t$- and $u$-channels. Momentum labels denote three-momenta. (b) Leading self-energy correction.}
\label{fig:rydbergDiagrams}
\end{figure}

The $s$-channel describes repeated two-body scattering (ladder diagrams). A representative contribution involving two soft-core vertices reads
\begin{equation}
	\delta\mathcal{M}_s\sim\int_{\vec k}\tilde U(\vp_1-\vec k)\tilde U(\vec k-\vp_3)\frac{1+f_{\vec k}+f_{\vec q_s-\vec k}}{\omega_s-\varepsilon_{\vec k}-\varepsilon_{\vec q_s-\vec k}+i0^+}\,,
\end{equation}
where $\omega_s=\varepsilon_{\vp_1}+\varepsilon_{\vp_2}$ and $\varepsilon_{\vp}=p^2/(2M)$ at leading order. Since $\tilde U(q)\sim U_0R_c^3$ for $q\lesssim R_c^{-1}$, with $\tilde U(q)$ rapidly decreasing at larger momentum transfers, the interaction vertices restrict the loop integration to a momentum-space volume $\sim R_c^{-3}$ around the external momenta. Writing $\vec k=\vp_1+\vec q$, the energy denominator becomes $-[(\vp_1-\vp_2)\cdot\vec q+q^2]/M+i0^+$, with characteristic energy scale $\sigma_\perp/(MR_c)$ for typical scattering pairs. In vacuum, each additional ladder insertion is therefore suppressed by $M|U_0|R_c/\sigma_\perp$. The statistical factor $1+f_{\vec k}+f_{\vec q_s-\vec k}$ provides an additional occupancy enhancement in the medium, such that neglecting these corrections requires $fM|U_0|R_c/\sigma_\perp\ll1$. For the background contact interaction, $g_{\mathrm{c}}=4\pi a/M$, we employ the low-energy vacuum scattering amplitude, assuming $|a|\sigma_\perp\ll1$, with $a$ the background $s$-wave scattering length.

The $t$- and $u$-channels describe particle-hole excitations of the surrounding medium. Unlike in the ladder diagrams, the direct contributions involve interaction vertices evaluated at the external momentum transfer, independently of the loop momentum. The loop integration thus probes the entire occupied momentum distribution, giving rise to collective vertex corrections of the form $\delta\mathcal{M}_i\sim\tilde V(q_i)^2\Pi_R(\omega_i,\vec q_i)$ for $i=t,u$, with $\omega_t=\varepsilon_{\vp_1}-\varepsilon_{\vp_3}$ and $\omega_u=\varepsilon_{\vp_1}-\varepsilon_{\vp_4}$. The retarded polarization function reads
\begin{equation}
	\label{eq:rydbergPolarization}
	\Pi_R(\omega,\vec q)=\int_{\vec k}\frac{f_{\vec k}-f_{\vec k+\vec q}}{\omega+\varepsilon_{\vec k}-\varepsilon_{\vec k+\vec q}+i0^+}
	\simeq-\int_{\vec k}\frac{\vec q\cdot\nabla_{\vec k}f_{\vec k}}{\omega-\vec k\cdot\vec q/M+i0^+}\,.
\end{equation}
Here, the last expression applies to soft momentum transfers, $q\lesssim R_c^{-1}\ll\sigma_z$.

The relative size of these collective corrections is governed by $\tilde V(q)\Pi_R(\omega,\vec q)$. For a Gaussian squeezed distribution, one finds $|\Pi_R|\lesssim Mn/\sigma_q^2$ up to numerical factors, where $n=\int_{\vp}f_{\vp}$ is the particle density and $\sigma_q^2=\sigma_z^2\cos^2\theta+\tfrac12\sigma_\perp^2\sin^2\theta$ is the momentum variance along the direction of the transfer $\vec q$, with $\theta$ measured relative to the longitudinal axis. The collective response is thus strongest for longitudinal momentum transfers. For smooth squeezed distributions without additional narrow momentum scales, we thus impose the conservative weak-coupling condition
\begin{equation}
	\label{eq:rydbergweak}
	\frac{Mn}{\sigma_z^2}\left(|g_{\mathrm{c}}|+|\tilde U(0)|\right)\ll1\,.
\end{equation}
Using $\tilde U(0)=2\pi^2U_0R_c^3/3$ and $n\sim f\sigma_z\sigma_\perp^2$, one finds that this condition is parametrically more restrictive than that obtained from the soft-core ladder diagrams. It also implies $fM|U_0|R_c^2\ll1$, the corresponding soft-core ladder condition at small relative momenta. Physically, it requires the characteristic mean-field interaction energy to be small compared with the longitudinal kinetic energy. We assume throughout that the quasiparticle and kinetic time-scale approximations remain valid.

Besides renormalizing the scattering vertex, interactions can modify the single-particle dispersion relation. At leading order [Fig.~\ref{fig:rydbergDiagrams}(b)], the self-energy yields
\begin{equation}
	\Sigma(\vp)=n[2g_{\mathrm{c}}+\tilde U(0)]+\int_{\vec k}\tilde U(\vp-\vec k)f_{\vec k}
	\simeq n[2g_{\mathrm{c}}+\tilde U(0)]+U_0f_{\vp}\,,
\end{equation}
where the last approximation follows from the localization of $\tilde U(\vp-\vec k)$ near $\vec k=\vp$ and $\int_{\vec q}\tilde U(q)=U_0$. The momentum-independent contribution merely shifts the entire single-particle spectrum and drops out of the energy balance of elastic scattering. The remaining contribution modifies the momentum dependence of the quasiparticle dispersion, $\varepsilon_{\vp}^{\mathrm{eff}}=p^2/(2M)+\Sigma(\vp)$. In particular, its contribution to the longitudinal group velocity, $\partial_{\pz}\Sigma(\vp)\sim U_0f/\sigma_z$, is smaller than the typical longitudinal free-particle velocity by a factor of order $fM|U_0|/\sigma_z^2$. This correction is parametrically small under the condition~\eqref{eq:rydbergweak}, and the dispersion can thus be approximated, up to a constant shift, by $\varepsilon_{\vp}=p^2/(2M)$.

Within this weak-coupling regime, large occupancies $f\gg1$ justify the classical limit of the bosonic Boltzmann equation for scattering among occupied modes,
\begin{equation}
	\label{eq:rydbergBoltzmann}
	\partial_t f_{\vp_1}=\frac12\int_{\vp_2,\vp_3,\vp_4}|\mathcal{M}|^2(2\pi)^4\delta^{(3)}(\vp_1+\vp_2-\vp_3-\vp_4)\,\delta(\varepsilon_{\vp_1}+\varepsilon_{\vp_2}-\varepsilon_{\vp_3}-\varepsilon_{\vp_4})\left[f_{\vp_3}f_{\vp_4}(f_{\vp_1}+f_{\vp_2})-f_{\vp_1}f_{\vp_2}(f_{\vp_3}+f_{\vp_4})\right],
\end{equation}
with the leading-order symmetrized scattering matrix element
\begin{equation}
	\mathcal{M}=2g_{\mathrm{c}}+\tilde U(q_t)+\tilde U(q_u)\,.
\end{equation}
Introducing the scattering weight $W(q)=\tilde U(q)^2+4g_{\mathrm{c}}\tilde U(q)$, we obtain
\begin{equation}
	|\mathcal{M}|^2=4g_{\mathrm{c}}^2+W(q_t)+W(q_u)+2\tilde U(q_t)\tilde U(q_u)\,.
\end{equation}
Since $\tilde U(q)$ is suppressed for $q\gg R_c^{-1}$, the interference between the $t$- and $u$-channel soft-core amplitudes contributes appreciably only when both momentum transfers are small. By momentum conservation, $\vec q_t+\vec q_u=\vp_1-\vp_2$, this requires nearly identical incoming momenta, a parametrically small region of the occupied momentum space. Neglecting this overlap and exploiting the symmetry of the collision integral under $\vp_3\leftrightarrow\vp_4$, we can replace $|\mathcal{M}|^2$ by $4g_{\mathrm{c}}^2+2W(q_t)$ inside the collision integral. The latter thus separates into a contact contribution and a soft contribution, with the interference between contact and soft-core scattering included in $W(q)$. We will assume that the residual contact collision term is negligible and that the net soft contribution yields positive diffusion.

\subsection{Longitudinal momentum diffusion}

The finite range of the soft-core interaction restricts the characteristic momentum transfer to $q\lesssim R_c^{-1}$. In the regime $R_c^{-1}\ll\sigma_z$, such transfers are small compared with the momentum scales over which the distribution varies, allowing us to expand the soft contribution to the collision integral in powers of $\vec q$. Denoting the incoming momenta by $\vp$ and $\vec k$ and the outgoing momenta by $\vp-\vec q$ and $\vec k+\vec q$, the energy-conserving delta function becomes $\delta[(\vec u\cdot\vec q-q^2)/M]$, where $\vec u=\vp-\vec k$. For typical scattering pairs, $|\vec u|\sim\sigma_\perp\gg q$, so that energy conservation reduces at leading order to $\vec u\cdot\vec q=0$. Small-angle scattering thus predominantly transfers momentum perpendicular to the relative velocity of the colliding particles.

To first order in $\vec q$, the gain--loss factor in \rf{eq:rydbergBoltzmann} becomes
\begin{equation}
	\mathcal{S}=-q_j\left[f_{\vec k}^2\,\partial_{p_j}f_{\vp}-f_{\vp}^2\,\partial_{k_j}f_{\vec k}\right]+\mathcal{O}(q^2)\,.
\end{equation}
The leading nonvanishing contribution to the collision integral is quadratic in the momentum transfer. Exploiting the symmetry under interchange of incoming and outgoing momenta, the resulting expression can be cast into the Landau form~\cite{Landau:1936,Lifshitz:1981},
\begin{equation}
	\label{eq:landau}
	C_{\mathrm{soft}}[f](\vp)=\partial_{p_i}\int_{\vec k}\mathcal{B}_{ij}(\vp-\vec k)\left[f_{\vec k}^2\,\partial_{p_j}f_{\vp}-f_{\vp}^2\,\partial_{k_j}f_{\vec k}\right],
\end{equation}
where the momentum-diffusion tensor is given by the second moment of the scattering rate,
\begin{equation}
\mathcal{B}_{ij}(\vec u) = \pi\int_{\vec q} W(q)\,q_iq_j\,\delta(\vec u\cdot\vec q/M)=\kappa\frac{\delta_{ij}-\hat u_i\hat u_j}{|\vec u|}\,.
\end{equation}
The tensor structure follows from the restriction of the momentum-transfer integral to the plane perpendicular to $\vec u$. At this order, the dependence of the soft collision operator on the microscopic interaction is contained in the transport coefficient
\begin{equation}
	\kappa=\frac{M}{8\pi}\int_0^\infty\dd q\,q^3W(q)\,.
\end{equation}
For the soft-core potential, we obtain $\kappa\simeq4.59\,MU_0^2R_c^2$ in the absence of background contact interactions. Unlike for Coulomb scattering, this integral is convergent at both small and large momentum transfers.

We now exploit the strong anisotropy of the distribution, $\sigma_z\ll\sigma_\perp$. Longitudinal derivatives are enhanced by $\sigma_\perp/\sigma_z$ relative to transverse derivatives, while the relative momentum of a typical scattering pair lies predominantly in the transverse plane. Writing $\vec u=(\vec u_\perp,u_z)$, the longitudinal component of the diffusion tensor becomes
\begin{equation}
	\mathcal{B}_{zz}(\vec u)=\kappa\frac{u_\perp^2}{(u_\perp^2+u_z^2)^{3/2}}\simeq\frac{\kappa}{|\vec p_\perp-\vec k_\perp|}\,.
\end{equation}
The leading-order expression is independent of both longitudinal momenta. The longitudinal drift contribution in \rf{eq:landau} therefore vanishes upon integration over $k_z$, since $\int\dd k_z\,\partial_{k_z}f_{\vec k}=0$. For typical scattering pairs, the mixed components $\mathcal{B}_{zi}$, with $i$ transverse, are additionally suppressed by $\sigma_z/\sigma_\perp$. Together with the hierarchy of momentum derivatives, this renders terms involving transverse derivatives subleading by $\sigma_z^2/\sigma_\perp^2\sim\xi^{-1}$.

This expansion is, however, not uniform over the occupied momentum space. For pairs with nearly equal transverse momenta, $|\vec p_\perp-\vec k_\perp|\lesssim\sigma_z$, the longitudinal component of the relative momentum can no longer be neglected in the diffusion tensor. Although this region occupies a fraction $\sim\sigma_z^2/\sigma_\perp^2$ of the transverse momentum space, the enhancement of the kernel at small relative momenta compensates one power of $\sigma_z/\sigma_\perp$. For smooth distributions without additional momentum scales, this region can therefore generate relative corrections of order $\sigma_z/\sigma_\perp\sim\xi^{-1/2}$ to the leading longitudinal collision operator.

Neglecting these corrections and the residual contact contribution, we recover the longitudinal diffusion equation~\eqref{eq:rydbergFP},
\begin{equation}
	\partial_t f_{\vp}=D[f](\pt)\,\partial_{\pz}^2 f_{\vp}\,,\qquad D[f](\pt)=\kappa\int_{\vec k}\frac{f_{\vec k}^2}{|\vec p_\perp-\vec k_\perp|}\,.
\end{equation}
As in the squeezed gluon system, collisions broaden the longitudinal momentum distribution while conserving the transverse distribution $N(\pt)$ at leading order. The accompanying redistribution of transverse momenta required by energy conservation is encoded in the subleading contributions to the collision operator.

Despite the different microscopic interactions, the resulting kinetic equation differs from that of squeezed gluons only through the transverse momentum dependence of the diffusion coefficient. Its quadratic dependence on $f$ implies that the collision operator is homogeneous of degree $m=3$ in the distribution function. Under longitudinal dilations, $D[D_\ell F](\pt)=\ell^{-1}D[F](\pt)$, which, together with the factor $\ell^2$ from the longitudinal derivatives, yields $C[D_\ell F]=\ell D_\ell C[F]$. The hydrodynamic equivalence \rf{eq:map}, including the time map $\dd t/\dd\tau=L$, thus applies unchanged. Performing the scaling analysis, we recover the nonexpanding scaling exponents $(\alpha,\beta,\gamma)=(-1/3,0,-1/3)$ and, for Bjorken expansion, the BMSS exponents. The transverse momentum dependence of the diffusion coefficient, however, leads to a different scaling function. While the fixed-point distribution remains Gaussian in $\pz$ at each $\pt$, its longitudinal width now generally depends on $\pt$. Without expansion, these widths grow as $T^{1/3}$, but with transverse-momentum-dependent prefactors.

\subsection{Conditions for experimental realization}
The emergence of the anisotropic scaling regime requires a separation of momentum scales, $R_c^{-1}\ll\sigma_z\ll\sigma_\perp$, together with large occupancies and sufficiently weak interactions. For negligible background contact interactions, the collective weak-coupling condition \rf{eq:rydbergweak}, combined with $n\sim f\sigma_z\sigma_\perp^2$, translates parametrically into the occupancy window
\begin{equation}
	1\ll f\ll\frac{\sigma_z}{M|U_0|R_c^3\sigma_\perp^2}\,.
\end{equation}
In particular, reducing the longitudinal width at fixed density enhances the collective response and can eventually invalidate the perturbative description.

Residual contact interactions provide a competing mechanism for longitudinal momentum broadening, since they are not restricted to small momentum transfers. Power counting the squeezed classical contact collision integral gives $\partial_t\vz|_{\mathrm{contact,cl}}\sim Mg_{\mathrm{c}}^2f^2\sigma_z^4\sigma_\perp^2$, whereas soft-core-induced diffusion gives $\partial_t\vz|_{\mathrm{soft}}\sim\kappa f^2\sigma_z\sigma_\perp$. In addition, spontaneous contact scattering into initially unoccupied modes, absent in the classical limit, occurs at a rate per particle of order $Mg_{\mathrm{c}}^2n\sigma_\perp$ and can transfer longitudinal momenta of order $\sigma_\perp$. Its contribution to the longitudinal variance is therefore of order $Mg_{\mathrm{c}}^2n\sigma_\perp^3$. Combining these parametric estimates and using $\kappa\sim MU_0^2R_c^2$, we obtain
\begin{equation}
	\frac{\partial_t\vz|_{\mathrm{contact}}}{\partial_t\vz|_{\mathrm{soft}}}\sim r^4 b\left(\frac{g_{\mathrm{c}}}{\tilde U(0)}\right)^2\left(1+\frac{b^3}{f}\right),\qquad r\equiv\sigma_zR_c\,,\qquad b\equiv\frac{\sigma_\perp}{\sigma_z}\,.
\end{equation}
Background contact interactions must therefore be increasingly suppressed as the separation between the momentum scales grows. In particular, spontaneous large-angle scattering can become relevant even at large occupancies in strongly anisotropic states. The interference between contact and soft-core scattering at small transfers is already included in the transport coefficient $\kappa$.

A further constraint arises from the interplay between large occupancies and the validity of the pairwise soft-core potential. For a Gaussian reference distribution $f_{\vp}=f_{\mathrm{peak}}\exp[-\pz^2/(2\sigma_z^2)-\pt^2/\sigma_\perp^2]$, the peak occupancy is $f_{\mathrm{peak}}=2(2\pi)^{3/2}n/(\sigma_z\sigma_\perp^2)$. Maintaining large occupancies together with $r,b\gg1$ therefore requires many particles within the interaction volume. Conversely, the derivation of the pairwise potential assumes that the expected number of Rydberg excitations within this volume remains small, parametrically $nR_c^3(\Omega/\Delta)^2\ll1$~\cite{Honer:2010zz,Balewski:2013ldp}. Together with the collective weak-coupling condition, these requirements yield the density window (up to numerical factors in the blockade criterion)
\begin{equation}
	\frac{b^2r^3}{2(2\pi)^{3/2}}\ll nR_c^3\ll\min\left[\left(\frac{\Delta}{\Omega}\right)^2,\frac{3r^2}{2\pi^2M|U_0|R_c^2}\right]\,.
\end{equation}
For illustration, $f_{\mathrm{peak}}\simeq10$, $b\simeq20$ and $r\simeq3$ require $nR_c^3\simeq3.4\times10^3$. Satisfying the above constraints simultaneously thus requires weak Rydberg dressing and a small soft-core interaction strength. However, reducing the interaction strength also increases the characteristic time scale for longitudinal broadening, $t_{\mathrm{diff}}\sim\sigma_z^2/D[f]$, which must remain small compared with the lifetime of the dressed gas. At fixed detuning, range and initial distribution, $t_{\mathrm{diff}}\propto\Omega^{-8}$ for negligible background contact interactions, whereas the single-particle Rydberg decay rate scales as $\Omega^2/\Delta^2$. Establishing an experimentally accessible parameter window therefore requires balancing perturbative control, collisional broadening, and loss and decoherence processes.

Independently of these experimental constraints, classical-statistical simulations of the nonlocal Gross--Pitaevskii equation~\cite{Henkel:2010} offer a direct means of testing the predicted scaling regime, including the $T^{1/3}$ growth of the longitudinal momentum width, its dependence on transverse momentum, and the robustness of the scaling solution against corrections to the longitudinal diffusion approximation.

\end{widetext}
\end{document}